\documentclass[aps,prl,twocolumn,aps,floatfix,showpacs,showkeys,superscriptaddress]{revtex4-1}

\usepackage{graphicx}
\usepackage{tikz}
\usepackage{subcaption}
\usepackage[justification=raggedright,singlelinecheck=false]{caption}

\usepackage{amssymb}
\usepackage{amsbsy}
\usepackage{amsmath}
\usepackage{epsfig}
\usepackage{color}
\usepackage{float}
\usepackage{xr-hyper}
\usepackage{bm}
\usepackage[colorlinks,linktocpage,bookmarks=false,citecolor=blue,linkcolor=red,urlcolor=blue]{hyperref}

\newcommand{\beg}{\begin{gather}}
\newcommand{\eeg}{\end{gather}}
\newcommand{\beq}{\begin{equation}}
\newcommand{\eeq}{\end{equation}}
\newcommand{\bea}{\begin{eqnarray}}
\newcommand{\eea}{\end{eqnarray}}

\newcommand{\be}{\begin{equation}}
\newcommand{\ee}{\end{equation}}
\def\ba{\begin{aligned}}
\def\ea{\end{aligned}}
\def\bes{\begin{subequations}}
\def\ees{\end{subequations}}
\def\bal{\begin{align}}
\def\eal{\end{align}}

\usepackage{soul}
\usepackage[normalem]{ulem} 
\usepackage{hyperref}

\begin{document}

\title{Disentanglement speed in disordered spin chains under single-site measurements}
\author{Lan Mi}
\affiliation{Department of Physics and Astronomy, University College London, Gower Street, London WC1E 6BT, United Kingdom}
\affiliation{Department of Physics, Blackett Laboratory, Imperial College London, London SW7 2AZ, United Kingdom}
\author{Madhumita Sarkar}
\author{Ralph Jason Costales}
\author{Sougato Bose}
\affiliation{Department of Physics and Astronomy, University College London, Gower Street, London WC1E 6BT, United Kingdom}
\author{Roopayan Ghosh}
\affiliation{Department of Physics and Astronomy, University College London, Gower Street, London WC1E 6BT, United Kingdom}
\affiliation{School of Basic Sciences, Indian Institute of Technology, Bhubaneswar, 752050, India.}
\thanks{roopayanghosh@iitbbs.ac.in}
\date{\today}

\begin{abstract}
Local quantum measurements offer a way to intervene in many-body dynamics
without modifying the Hamiltonian. We study a disordered Heisenberg chain
in which a single edge spin is repeatedly subjected to nonselective
projective measurements in the $X$ or $Z$ basis, and compare each
monitored evolution with a matched unmeasured one. The measurements suppress the half-chain logarithmic negativity and we ask how fast this
disentanglement proceeds. We find that the speed of disentanglement
depends nonmonotonically on the measurement interval. It is slowest for
very frequent measurements, which approach a local Zeno limit, and is
maximal at an intermediate interval that scales inversely with disorder
and is set by local energy scales at the measured site. However, its effect on entanglement is controlled by the many-body dynamics. Disorder confines
the disturbance near the measured spin, where its local imprint grows even
as the suppression of entanglement across the chain weakens.
$X$-basis measurements, which are incompatible with the conserved
magnetization, suppress entanglement more strongly than Z-basis measurements, particularly for infrequent measurements. A spectral analysis of the one-cycle measurement channel
accounts for the Zeno limit, the scaling of the optimal interval and the
basis dependence. Our results establish single-site measurements as a
controllable, physical intervention for probing how quantum coherence at
one site shapes entanglement in disordered many-body systems.
\end{abstract}
\maketitle

\section{Introduction}
The coupling of a quantum system to an environment generally suppresses
local coherence and drives the system away from purely unitary
dynamics~\cite{Zurek_2003,Breuer_2002,Schlosshauer_2019}. Quantum
measurements provide a distinct and controllable form of nonunitary
intervention: unlike a conventional quench, which modifies the
Hamiltonian, a measurement can induce nonequilibrium dynamics while
leaving the Hamiltonian unchanged. This idea of a measurement quench was
demonstrated in many-body systems through a local projective measurement,
showing that a measurement on a single degree of freedom can generate
dynamics throughout an interacting system~\cite{Bayat_2018}. Repeated
measurements therefore provide a natural setting in which to ask how a
controlled local quantum intervention modifies the subsequent dynamics and
correlations of a many-body system.

A major development in this direction has been the study of
measurement-induced entanglement transitions in hybrid quantum circuits,
where unitary evolution is interspersed with projective
measurements~\cite{Fisher_2023,Baumer_2024,Sang_2023,Potter_2022}. These
systems exhibit transitions between volume-law and area-law entanglement
controlled by the measurement
probability~\cite{Li_2018,Skinner_2019,Li_2019,Hoke_2023,Chan_2019,Gullans_2020,Lunt_2022},
arising from the competition between entanglement generation under unitary
evolution and its disruption by measurements. In the limit of sufficiently
frequent measurements, the dynamics instead becomes confined to a
restricted subspace, a manifestation of the quantum Zeno
effect~\cite{Misra_1977,Itano_1990,Facchi_2002,Facchi_2008,Li_2018}. These
results establish measurements as a powerful means of modifying many-body
dynamics without changing the underlying Hamiltonian.

Most studies of measurement-induced dynamics focus on measurements
distributed probabilistically throughout spacetime and on their
consequences for steady-state entanglement or measurement-induced phase
transitions. Here we consider a complementary setting in which the
intervention is spatially localized and temporally regular, related to
earlier studies of local monitoring and dephasing in many-body
chains~\cite{Froml_2019,Dolgirev_2020,Snizhko_2020}. We subject a single
fixed site to nonselective projective measurements at controlled
intervals. This protocol isolates the response to a local quantum
intervention and allows its influence to be followed as it propagates
through the many-body system. The measurement interval then provides a
direct control parameter for the competition between the unitary
propagation of the disturbance and its repeated interruption by
measurement.

Disordered many-body systems provide a particularly natural setting in
which to study this problem. In delocalized systems, a local intervention
can spread efficiently through the many-body dynamics, whereas in the
many-body localized regime~\cite{Nandkishore_2015,Abanin_2019,Pal_2010,Luitz_2015}
the dynamics is constrained by quasi-local integrals of motion, or
$l$-bits~\cite{Serbyn_2013a,Huse_2014}, and correlations spread only
slowly~\cite{Znidaric_2008,Bardarson_2012,Serbyn_2013b}. The spatial extent
and temporal response to a local measurement can therefore depend
sensitively on the degree of localization and on the measurement basis.
This basis dependence has been demonstrated for measurement-induced
transitions in MBL systems: when measurements are performed
probabilistically across the system, a finite critical measurement
probability occurs when the measurement basis is scrambled by the MBL
dynamics, whereas measurements aligned with the localized degrees of
freedom can produce a transition at arbitrarily small measurement
probability~\cite{Lunt_2020}. Rather than studying the resulting
transition, we use localization as a means of tuning the propagation of a
controlled local intervention, and examine how the magnitude and
characteristic timescale of the response change between delocalized and
localized regimes.

We study a disordered Heisenberg chain in which a single edge spin is
repeatedly subjected to nonselective projective measurements in the $X$ or
$Z$ basis, and compare each monitored evolution with a matched unmeasured
one. Because the measurement outcomes are discarded, the dynamics is
generated by a fixed one-cycle quantum channel, which drives the chain
towards a separable state for any measurement interval. The measurements
therefore eventually remove all entanglement between the two halves of the
chain, and the physically relevant question is how fast they do so. We
find that this disentanglement speed, characterized through the half-chain
logarithmic negativity~\cite{Vidal_2002,Plenio_2005,Calabrese_2012},
depends nonmonotonically on the measurement interval. It is slowest for
very frequent measurements, which approach a local Zeno limit, and maximal
at an intermediate interval that shifts to shorter times with increasing
disorder. This optimal interval is set by local energy scales at the
measured site, whereas the size of the effect is controlled by the
many-body dynamics: disorder enhances the local imprint of the measurement
but weakens its effect on entanglement across the chain. The two
measurement bases give similar suppression near the optimum and separate
at longer intervals, where $X$ measurements, which are incompatible with
the conserved magnetization, remain more effective. A spectral analysis of
the one-cycle channel explains these trends: it yields a rigorous Zeno
bound on all decay rates, traces the basis dependence to the symmetry of
the Hamiltonian, and shows that entanglement is removed fastest when the
channel eigenmodes coincide with the energy coherences of the Hamiltonian.

Our protocol can also be viewed in the light of the recently introduced
quantum Liang information flow~\cite{Liang_2016,Yi_2022,Ghosh_2025}, an
intervention-based probe of causal influence in quantum spin chains.
Whereas the Liang construction compares dynamics with and without a
subsystem, here the intervention is a physical quantum measurement, which
leaves the Hamiltonian and the connectivity of the chain unchanged and
dephases the state only with respect to a chosen basis of the measured
site. The response thus probes how the quantum coherence of a single site
influences entanglement elsewhere in the system, and its dependence on the
measurement basis has no counterpart in a removal-based intervention.

\section{Model Hamiltonian and Methods}
\label{sec:model}

\begin{figure}[t]
    \centering

    \begin{subfigure}{0.7\columnwidth}
        \centering
        \caption{}\includegraphics[width=\linewidth]{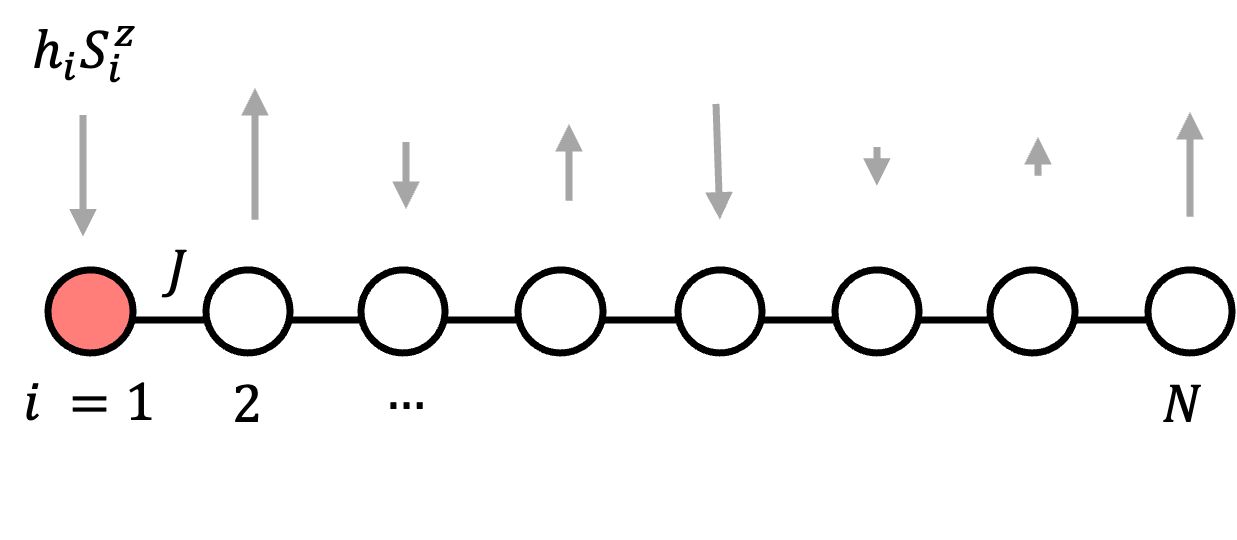}
        
        \label{fig:protocol_chain}
    \end{subfigure}

    \vspace{0.5em}
 
    \begin{subfigure}{0.7\columnwidth}
        \centering
         \caption{}\begin{tikzpicture}[x=\linewidth, y=\linewidth, font=\small]
    \foreach \site in {0.22,0.325,0.43,0.535,0.64,0.745,0.85,0.955} {
        \draw[line width=0.55pt] (\site,0.11) -- (\site,0.74);
    }
    \foreach \step in {0.20,0.35,0.50,0.65} {
        \fill[cyan!24,rounded corners=2pt]
            (0.175,{\step-0.040}) rectangle (0.99,{\step+0.040});
        \node at (0.57,\step) {$U(\Delta t)$};
    }
    \foreach \step in {0.275,0.425,0.575} {
        \fill[red] (0.22,\step) circle[radius=1.35pt];
    }
    \node[anchor=east,inner sep=0pt] at (0.19,0.275) {$\mathcal{M}_{\alpha}$};

    \draw[->,line width=0.55pt,black!65] (0.068,0.045) -- (0.068,0.79);
    \node[left,inner sep=2pt,black!80] at (0.068,0.76) {$t$};
\end{tikzpicture}
      
        \label{fig:protocol_time}
    \end{subfigure}

    \caption{
    Schematic of the model and local measurement protocol.
    (a) A disordered Heisenberg chain with nearest-neighbour coupling and
    onsite random fields $h_iS_i^z$, $h_i\in[-W,W]$. The first site,
    highlighted in red, is the measured site $i_0=1$.
    (b) An initial unitary evolution of duration
    $t_{\rm start}=0.1\,J^{-1}$ precedes the first measurement.
    Subsequent cycles consist of unitary evolution for $\Delta t$
    followed by a non-selective measurement $\mathcal M_\alpha$
    on the first site, with $\alpha=X,Z$.
    }
    \label{fig:local_measurement_protocol}
\end{figure}

We study a one-dimensional spin-$\tfrac{1}{2}$ chain of $N$ sites, illustrated
in Fig.~\ref{fig:local_measurement_protocol}(a), governed by the disordered
Heisenberg Hamiltonian
\begin{equation}
  H
  =
  J\sum_{i=1}^{N-1}\mathbf{S}_{i}\cdot\mathbf{S}_{i+1}
  +
  \sum_{i=1}^{N} h_i S_i^z,
  \label{eq:H}
\end{equation}
where $\mathbf{S}_{i}=\tfrac{1}{2}\boldsymbol{\sigma}_{i}$ are
spin-$\tfrac{1}{2}$ operators, $\boldsymbol{\sigma}_{i}$ are the Pauli
matrices acting on site $i$, and $J$ is the exchange coupling. The first
term in Eq.~\eqref{eq:H} is the isotropic nearest-neighbour Heisenberg
exchange with open boundary conditions, while the second term is a static
random magnetic field along the $z$ axis. The fields are independently drawn
from a uniform distribution,
$h_i\in[-W,W]$, where $W$ is the disorder strength. Throughout, we set
$J=1$. The Hamiltonian conserves the total magnetization
$S^z_{\mathrm{tot}}=\sum_{i=1}^{N}S_i^z$, and our initial state lies in the
half-filled sector $S^z_{\mathrm{tot}}=0$.

The local monitoring protocol is illustrated in
Fig.~\ref{fig:local_measurement_protocol}(b). We interrupt the unitary
evolution at regular intervals $\Delta t$ by performing a projective
measurement on a fixed site $i_0=1$ at the end of the chain. We consider
measurements in either the $Z$ or $X$ basis, with projectors
\begin{equation}
  P_{\pm}^{(\alpha)}
  =
  \frac{1}{2}\left(I\pm\sigma_{i_0}^{\alpha}\right),
  \qquad
  \alpha=X,Z.
  \label{eq:projectors}
\end{equation}
Since the measurement outcomes are not retained, a single measurement is
described by the non-selective quantum channel
\begin{equation}
  \mathcal{M}_{\alpha}[\rho]
  =
  \sum_{m=\pm}
  P_m^{(\alpha)}\rho P_m^{(\alpha)}
  =
  \frac{1}{2}
  \left(
  \rho+
  \sigma_{i_0}^{\alpha}\rho\sigma_{i_0}^{\alpha}
  \right).
  \label{eq:Mchannel}
\end{equation}
This is a completely positive trace-preserving (CPTP) map that implements
local dephasing in the measurement basis. It is also an orthogonal
projector on operator space, $\mathcal{M}_\alpha^2=\mathcal{M}_\alpha$, and
is self-adjoint with respect to the Hilbert--Schmidt inner product. It
removes every operator component that anticommutes with
$\sigma^\alpha_{i_0}$, which is half of operator space. The two bases
differ in how this projector sits relative to the Hamiltonian: $H$
conserves $S^z_{\rm tot}$, so $\sigma^z_{i_0}$ is compatible with the
symmetry of $H$ and, at strong disorder, approximately with its local
integrals of motion, whereas $\sigma^x_{i_0}$ changes $S^z_{\rm tot}$ and
is compatible with neither.

Between measurements, the system evolves unitarily for a time $\Delta t$,
\begin{equation}
  \mathcal{U}_{\Delta t}[\rho]
  =
  U(\Delta t)\rho U^\dagger(\Delta t),
  \qquad
  U(\Delta t)=e^{-iH\Delta t}.
  \label{eq:unitarychannel}
\end{equation}
One unitary interval followed by one non-selective measurement defines a
single Floquet cycle,
\begin{equation}
  \mathcal{F}_{\alpha}(\Delta t)
  =
  \mathcal{M}_{\alpha}\circ\mathcal{U}_{\Delta t},
  \label{eq:floquetchannel}
\end{equation}
so that the periodically repeated unitary--measurement dynamics is
generated by a single, fixed CPTP map applied once per measurement
period~\cite{Yoshimura_2024,Friedman_2023}. In Kraus form,
\begin{equation}
  \mathcal{F}_{\alpha}[\rho]
  =
  \sum_{m=\pm}
  K_m^{(\alpha)}
  \rho
  K_m^{(\alpha)\dagger},
  \qquad
  K_m^{(\alpha)}
  =
  P_m^{(\alpha)}U(\Delta t),
  \label{eq:Kraus}
\end{equation}
with $\sum_m K_m^{(\alpha)\dagger}K_m^{(\alpha)}=I$.
Because measurement outcomes are discarded, the density matrix
evolves deterministically.

Let $\rho_0$ denote the state prepared at physical time $t=0$.
Before the first measurement, the system evolves unitarily for
$t_{\rm start}$. The state immediately after this measurement is
\begin{equation}
  \rho_{\rm start}
  =
  \mathcal M_\alpha\circ\mathcal U_{t_{\rm start}}[\rho_0].
  \label{eq:preparedstate}
\end{equation}
Subsequent measurements occur at
$t_n=t_{\rm start}+n\Delta t$. Immediately after the measurement
at $t_n$, the state is
\begin{equation}
  \rho(t_n^+)
  =
  \mathcal F_\alpha^{\,n}[\rho_{\rm start}],
  \qquad n=0,1,2,\ldots .
  \label{eq:ncycle}
\end{equation}
Here $t_n^+$ denotes the instant immediately after measurement.

For spectral analysis we vectorize the density matrix by stacking
its columns, $|\rho\rangle\rangle$. During the periodic stage,
\[
|\rho(t_{n+1}^+)\rangle\rangle
=
F_\alpha(\Delta t)|\rho(t_n^+)\rangle\rangle,
\]
with
\begin{equation}
  F_{\alpha}(\Delta t)
  =
  \sum_{m=\pm}
  K_m^{(\alpha)*}\otimes K_m^{(\alpha)},
  F_{\alpha}(\Delta t)|R_a\rangle\rangle
  =
  \lambda_a(\Delta t)|R_a\rangle\rangle .
  \label{eq:Fmatrix}
\end{equation}
In the eigenoperator basis of $H$,
$|E_{ab}\rangle\rangle\equiv|E_a\rangle\langle E_b|$, the unitary part is
diagonal with eigenvalues $e^{-i(E_a-E_b)\Delta t}$ on the unit circle.
Because the measurement acts on a single site, operator space factorizes
as $\mathcal{B}(\mathbb{C}^2)_{i_0}\otimes\mathcal{B}(\mathbb{C}^{2^{N-1}})$.
On the measured site, $\mathcal{M}_\alpha$ keeps the two Pauli operators
that commute with $\sigma^\alpha_{i_0}$ ($I$ and $\sigma^\alpha_{i_0}$) and
annihilates the two that anticommute with it. It therefore has rank
$2\cdot4^{N-1}=d^2/2$, with $d=2^N$. Since $\mathcal{U}_{\Delta t}$ is
invertible, $\mathcal{F}_\alpha$ has the same rank, and its kernel is
$\mathcal{U}_{\Delta t}^{-1}(\ker\mathcal{M}_\alpha)$. Exactly half of its
eigenvalues are therefore zero, for every $H$, $W$ and $\Delta t$. The
nonzero spectrum coincides with that of
$\mathcal{M}_\alpha\mathcal{U}_{\Delta t}\mathcal{M}_\alpha$, the
compression of the diagonal unitary onto the range of
$\mathcal{M}_\alpha$, and so lies inside the unit disk,
$|\lambda_a|\le1$. A mode with $|\lambda_a|<1$ decays at the
rate $\gamma_a=-\ln|\lambda_a|/\Delta t$ per unit time. How the spectrum
moves inward from the unit circle as $\Delta t$ and $W$ are varied
therefore characterizes how the repeated local measurements reshape the
stroboscopic dynamics; we return to it in Sec.~\ref{sec:spectral}.

Let $s=t-t_{\mathrm{start}}$ denote the time elapsed since the first
measurement. After $n$ subsequent cycles, $s=n\Delta t$.In the limit
$\Delta t\to0$ with $s$ held fixed, the repeated
measurements generate quantum Zeno dynamics~\cite{Facchi_2008},
\begin{equation}
  \bigl[\mathcal{F}_\alpha(\Delta t)\bigr]^n
  \xrightarrow[\;n\Delta t=s\;]{\Delta t\to0}
  \mathcal{M}_\alpha
  e^{s\,\mathcal{M}_\alpha\mathcal{L}\mathcal{M}_\alpha},
  \qquad
  \mathcal{L}[\rho]=-i[H,\rho].
  \label{eq:zenolimit}
\end{equation}

The many-body dynamics is not frozen. It is restricted to the operator
subspace retained by $\mathcal{M}_\alpha$ and generated by the projected
Liouvillian, so that the dynamics no longer couples into the dephased
components at the measured site. Correspondingly, all decay rates
$\gamma_a$ vanish as $\Delta t\to0$. In the opposite limit the system
evolves almost freely between rare measurements. The disturbance caused
by the measurements is therefore expected to be largest at an
intermediate interval, set by the local dynamical timescale at
$i_0$, which is itself controlled by the disorder strength.

\subsection*{Numerical protocol and entanglement diagnostics}

We simulate the full many-body density matrix using exact
diagonalization, without truncating the Hilbert space. For the $N=8$
results, the numerical time step is $\delta t=0.01\,J^{-1}$.
We evolve to $t_{\max}=50\,J^{-1}$ for the single-site relative
entropy in Fig.~\ref{fig:relent-grid} and to
$t_{\max}=30\,J^{-1}$ for the half-chain logarithmic negativity
in Figs.~\ref{fig:negativity-frequency} and \ref{fig:zeno-peak}.
In these simulations, the first measurement is applied at
$t_{\mathrm{start}}=0.1\,J^{-1}$ for both bases and all measurement
intervals. Subsequent measurements are separated by an interval $\Delta t$,
which we vary to study the suppression of half-chain entanglement.
For the spectral analysis in Sec.~\ref{sec:spectral}, we diagonalize
the one-cycle channel for $N=6$.

Unless otherwise stated, the state prepared at $t=0$ is
$\rho_0=|\psi_0\rangle\langle\psi_0|$, where
\begin{equation}
  |\psi_0\rangle=|{\uparrow\downarrow\uparrow\downarrow}\cdots\rangle,
  \label{eq:initialstate}
\end{equation}
which lies in the $S^z_{\mathrm{tot}}=0$ sector. Reported quantities are
averaged over $N_{\rm dis}=\,100$
disorder realizations, with the random fields $\{h_i\}$ resampled for
each realization; for the light-cone analysis we also use up to $100$
realizations.

We characterize the dynamics using the half-chain bipartition
$A=\{1,\ldots,N/2\}$ and $B=\{N/2+1,\ldots,N\}$. As our entanglement
diagnostic we use the logarithmic negativity~\cite{VidalWerner2002,Plenio2005},
\begin{equation}
  \mathcal{E}_{1/2}
  =
  \log_{2}
  \left\|
  \rho^{T_A}
  \right\|_1
  =
  \log_{2}\sum_k|\mu_k|,
  \label{eq:logneg}
\end{equation}
where $\rho^{T_A}$ is the partial transpose with respect to $A$,
$\|\cdot\|_1$ is the trace norm, and $\mu_k$ are the eigenvalues of
$\rho^{T_A}$. The logarithmic negativity is an entanglement monotone that
vanishes for separable states and remains meaningful when the global state
is mixed, as it is under non-selective measurements; although it does not
detect all forms of mixed-state entanglement, it is the standard
computable diagnostic for mixed many-body states. The half-chain von
Neumann entropy, by contrast, also registers the classical mixedness that
the measurement injects: a single measurement can remove all entanglement
while leaving the subsystem entropy unchanged
(Appendix~\ref{app:two_site}). We therefore use $\mathcal{E}_{1/2}$
throughout to characterize half-chain entanglement.

To isolate the effect of the measurements from the underlying unitary
dynamics, each monitored evolution is compared with a matched
no-measurement evolution with the same disorder realization and initial
state,
\begin{equation}
  \Delta\mathcal{E}_{1/2}(t)
  =
  \mathcal{E}_{1/2}^{\rm meas}(t)
  -
  \mathcal{E}_{1/2}^{\rm no\;meas}(t).
  \label{eq:deltaE}
\end{equation}
With this convention $\Delta\mathcal{E}_{1/2}<0$ signals
measurement-induced suppression of entanglement, and we quantify its
strength by $\min_t\Delta\mathcal{E}_{1/2}(t)$.
For the site-resolved light cone we use the relative entropy between the
single-site reduced states of the unmeasured and measured evolutions,
defined in Eq.~\eqref{eq:Dq}. All logarithms are base $2$.

\section{Numerical Results}
\label{sec:results}

We now study how a periodically measured site affects the rest of the
random-field Heisenberg chain. Throughout, each monitored evolution is
compared with a matched no-measurement reference with the same initial
state and disorder realization, which separates the measurement-induced
response from the background dynamics generated by $H$. We first follow
the disturbance as it spreads away from the measured site
(Sec.~\ref{sec:lightcone}) and then quantify its effect on the
entanglement between the two halves of the chain
(Sec.~\ref{sec:negativity}). Unless otherwise stated, results are averaged
over disorder realizations and all logarithms are base $2$.

\subsection{Spreading of the measurement-induced disturbance}
\label{sec:lightcone}

We quantify the measurement-induced disturbance at site $q$ through the
quantum relative entropy between the single-site reduced states of the
measured and unmeasured evolutions,
\begin{align}
  D_q(t)
  &=
  D\!\left(\rho_q^{\rm no}(t)\,\|\,\rho_q^{\rm meas}(t)\right) \nonumber\\
  &=
  \mathrm{Tr}\!\left[
  \rho_q^{\rm no}(t)
  \left(
  \log\rho_q^{\rm no}(t)
  -
  \log\rho_q^{\rm meas}(t)
  \right)
  \right],
  \label{eq:Dq}
\end{align}
where $\rho_q(t)$ is obtained by tracing out all sites except $q$. Thus,
$D_q(t)$ vanishes if and only if the two evolutions yield identical local
states at site $q$, providing a measure of the spatial spreading of the
measurement-induced disturbance.

The propagation of this disturbance is constrained by two features of the
model. First, a non-selective measurement on site $i_0$ cannot
instantaneously alter the reduced state of any other site, so that at the
time of measurement,
\[
\rho_q'=\rho_q,\qquad q\neq i_0,
\]
where $\rho_q'=\operatorname{Tr}_{\neq q}\mathcal{M}_\alpha[\rho]$ and
$\rho_q=\operatorname{Tr}_{\neq q}\rho$. Any disturbance away from the
measured site must therefore arise through subsequent Hamiltonian
dynamics. Second, since $H$ conserves $S^z_{\rm tot}$ and the initial
N\'eel state belongs to a fixed magnetization sector, the unmeasured
single-site states remain diagonal in the $z$ basis. An $X$-basis
measurement directly removes the local $z$-polarization, whereas a
$Z$-basis measurement leaves the local reduced state unchanged and affects
it only indirectly, through the removal of coherences between the measured
site and the rest of the chain. Consequently, the two measurement bases can
produce markedly different local disturbance profiles.

\begin{figure*}[t]
  \centering
  \includegraphics[width=\textwidth]{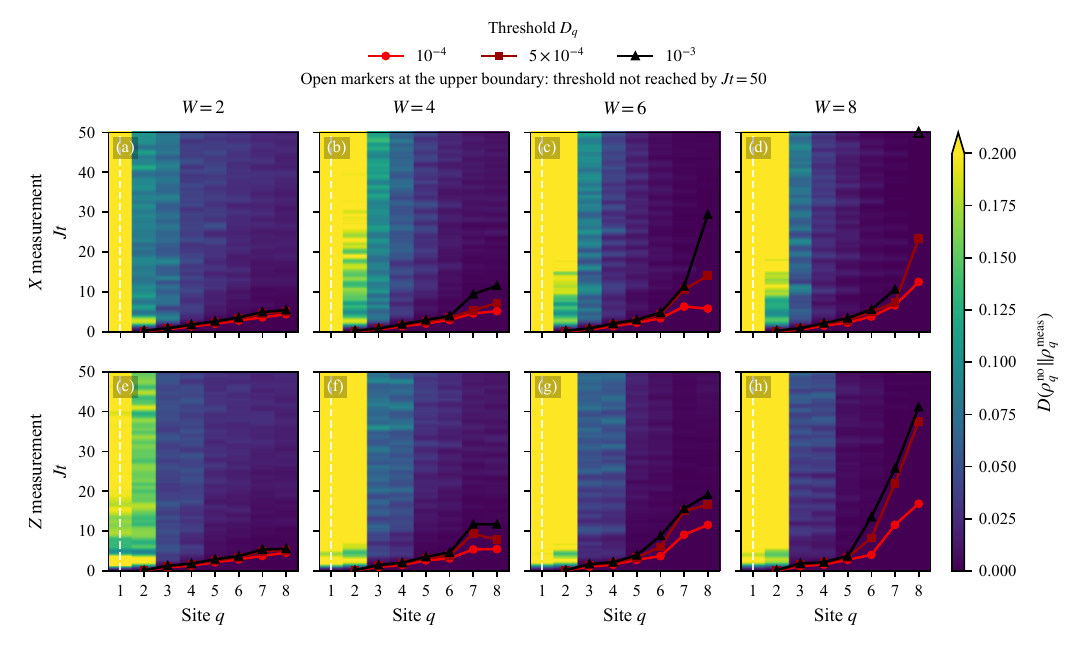}
  \caption{Measurement-induced disturbance
    $D_q(t)=D(\rho_q^{\rm no}\|\rho_q^{\rm meas})$
    for an $N=8$ random-field Heisenberg chain initialized in the
    N\'eel state, with measurement interval $\Delta t=0.4\,J^{-1}$
    at site $q=1$ (white dashed line).
    Panels (a-d) and (e-h) show $X$- and $Z$-basis measurements,
    respectively; columns correspond to $W=2,4,6,8$.
    Results are averaged over 100 disorder realizations.
    The colour scale is capped at $D_q=0.2$.
    Filled markers show the first crossing of
    $D_{\rm th}=10^{-4}$, $5\times10^{-4}$ and $10^{-3}$.
    Open markers indicate thresholds not reached by $t=50\,J^{-1}$.}
  \label{fig:relent-grid}
\end{figure*}

Figure~\ref{fig:relent-grid} shows $D_q(t)$ for both bases and increasing
disorder at $\Delta t=0.4\,J^{-1}$, which lies close to the optimal
interval found for the negativity at strong disorder
(Sec.~\ref{sec:negativity}). The threshold lines give the arrival time of
the disturbance at each site and make the front explicit.

\textit{Local disturbance.}
The disturbance is largest at the measured site and its nearest neighbour,
and its magnitude there increases with disorder: for $W\geq 4$, it
saturates the colour scale on the first two sites at almost all times.
This increase reflects the persistence of local polarization in the
unmeasured reference state, rather than a stronger measurement effect. An
$X$ measurement removes this polarization, while the nearest neighbour
acquires a corresponding disturbance through the exchange interaction. At
weak disorder, the reference state itself relaxes towards an unpolarized
state, leaving less local structure for the measurement to destroy. For a
$Z$ measurement, the near-site disturbance instead builds up over
$t\sim 5$--$10\,J^{-1}$, since the measurement leaves the initial local
populations unchanged and affects them only through coherences generated
during the subsequent dynamics.

\textit{Spatial spreading.}
At $W=2$, the disturbance reaches the entire chain within
$t\sim 5\,J^{-1}$ for both measurement bases, with arrival times
increasing approximately linearly with distance from the measured site.
Increasing disorder delays the propagation, particularly towards the far
end of the chain. At $W=8$, the last sites are reached only after several
tens of $J^{-1}$, and the disturbance there is orders of magnitude smaller
than near the measured site. This behaviour is consistent with the
logarithmic light cone expected in many-body localized systems, although
the chain length considered here is too short to establish the form of the
spreading law.

\textit{Local disturbance and global response.}
A small value of $D_q$ does not necessarily imply that the measured and
unmeasured states are globally similar; it only indicates that their
single-site reduced density matrices are close. This is most evident in the
clean chain ($W=0$, $N=8$, $\Delta t=0.4\,J^{-1}$; not shown). There, the
late-time ($t>15\,J^{-1}$) disturbance at the measured site is relatively
small, with $D_1\simeq 0.04$ for an $X$ measurement and $D_1\simeq 0.07$
for a $Z$ measurement, so that the $X$ measurement appears to disturb the
chain less. Globally, the opposite is true. An $X$ measurement breaks
conservation of $S^z_{\rm tot}$ and drives the chain towards the
infinite-temperature state $I/d$: the purity of the measured state falls
from $1$ to $0.055$ at $t=30\,J^{-1}$, and evolving further (not shown) to
$0.010$ at $t=100\,J^{-1}$, compared with $1/d\simeq0.004$. The reference
remains pure, but it is itself nearly unpolarized locally, so the
single-site states of the two evolutions nearly coincide despite their very
different global properties. A $Z$ measurement, in contrast, preserves
$S^z_{\rm tot}$ and confines the dynamics to the zero-magnetization sector,
where it relaxes more slowly: its purity is $0.083$ at $t=30\,J^{-1}$,
compared with the sector value $1/70$. Local structure that differs from
the reference therefore persists longer, and $D_q$ remains larger. In the
delocalized regime, the information about the measurement is thus carried
mainly by non-local correlations. These are invisible to single-site
diagnostics but are precisely what the half-chain negativity of
Sec.~\ref{sec:negativity} captures.

\textit{Measurement-basis dependence.}
The distinction between the two measurement bases becomes more pronounced
at strong disorder. At $W=8$, the disorder-averaged relative entropy at site $q=7$
first reaches $10^{-3}$ bits at approximately $26\,J^{-1}$
for $Z$ measurements, compared with $11\,J^{-1}$ for
$X$ measurements. At the open end ($q=8$) the comparison between bases is less clear-cut. This behaviour can be understood within the $l$-bit picture of many-body localization~\cite{Nandkishore_2015}. Deep in the localized regime, the
physical spin operator is related to a local integral of motion through
$\sigma_1^z=\tau_1^z+O(J/W)$. If this relation were exact, the $Z$
measurement would commute with the dynamics and, by the no-signalling
property above, leave the reduced states of all other sites unchanged. The
small dressing of the physical spin operator therefore provides the only
route for the disturbance to propagate away from the measured site. An $X$
measurement, being incompatible with $\tau_1^z$, can instead change the
local $l$-bit configuration. The resulting dephasing of distant $l$-bits
through exponentially decaying effective interactions of the form
$J_{1j}\tau_1^z\tau_j^z$ occurs on timescales set by
$1/J_{1j}$~\cite{Lunt_2020}. This basis dependence will reappear in the
spectral properties of the Floquet measurement channel discussed below.

\subsection{Measurement-induced suppression of half-chain entanglement}
\label{sec:negativity}

\begin{figure*}[t]
  \centering  \includegraphics[width=0.9\textwidth]{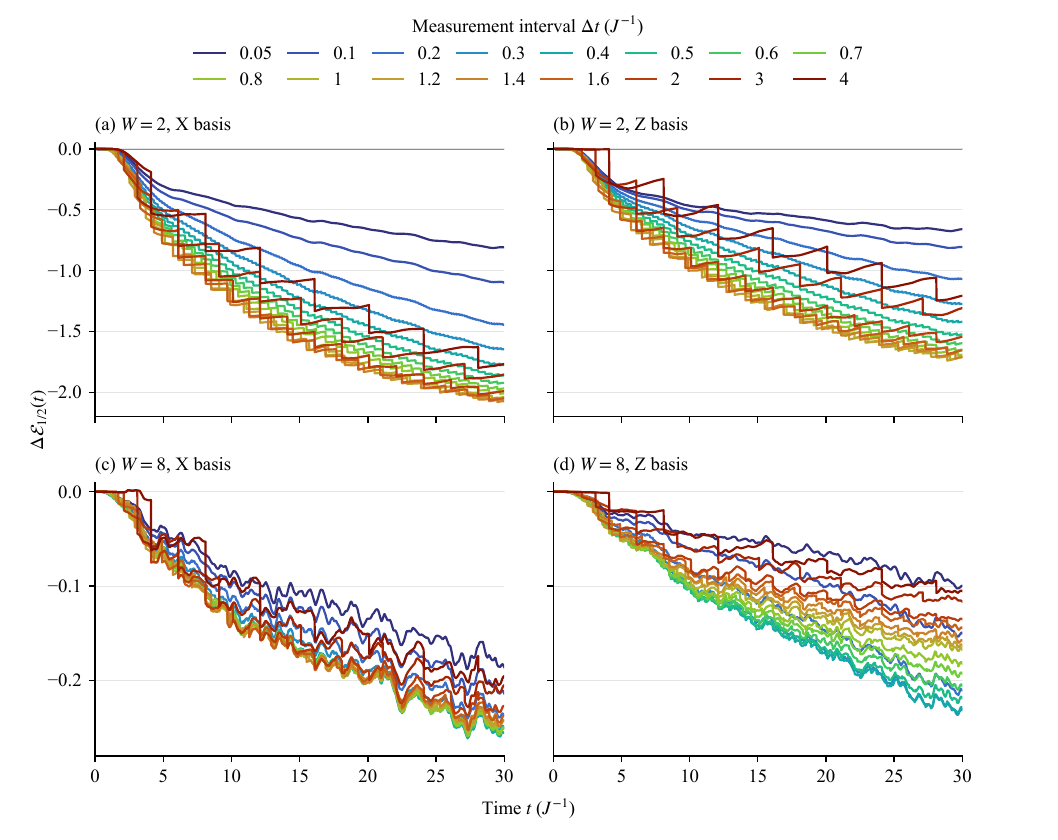}

  \caption{Measurement-induced change in the half-chain logarithmic
  negativity,
  $\Delta\mathcal{E}_{1/2}(t)
  =\mathcal{E}_{1/2}^{\rm meas}(t)
  -\mathcal{E}_{1/2}^{\rm no\;meas}(t)$,
  for an $N=8$ random-field Heisenberg chain initialized in the
  N\'eel state, with the bipartition at the chain centre.
  Curves correspond to the measurement intervals listed in the
  shared legend and are averaged over 100 disorder realizations.
  Panels (a,b) show $W=2$ and panels (c,d) show $W=8$;
  left and right columns correspond to $X$- and $Z$-basis
  measurements, respectively.
  The vertical scale is shared within each row but differs
  between the two rows.}
  \label{fig:negativity-frequency}
\end{figure*}

We now turn to the entanglement between the two halves of the chain,
$A=\{1,\dots,N/2\}$ and $B=\{N/2+1,\dots,N\}$, quantified by the change in
logarithmic negativity $\Delta\mathcal{E}_{1/2}(t)$ defined in
Eq.~\eqref{eq:deltaE}. Figure~\ref{fig:negativity-frequency} shows its time
dependence for different measurement intervals at weak ($W=2$) and strong
($W=8$) disorder.

\textit{Time dependence.}
Once the measurement-induced disturbance reaches the central cut,
$\Delta\mathcal{E}_{1/2}(t)$ becomes negative, indicating a reduction of
entanglement between the two halves of the chain. The onset is delayed by
the time required for the disturbance to propagate from the measured edge
to the cut, consistent with the fronts in Fig.~\ref{fig:relent-grid}. For
long intervals ($\Delta t\gtrsim 2\,J^{-1}$), the curves develop a sawtooth
structure: each measurement produces an abrupt reduction in entanglement,
followed by partial recovery during the subsequent unitary evolution. The
measurement removes coherences that support entanglement across the cut,
while the Hamiltonian regenerates some of them between successive
measurements, as illustrated by the two-site model in
Appendix~\ref{app:two_site}. At shorter intervals, the individual steps
merge into a smoother decrease.

\textit{Disorder dependence.}
The magnitude of the suppression decreases markedly with disorder. At
$W=2$, $|\Delta\mathcal{E}_{1/2}|$ reaches approximately $1$--$2$ by
$t=30\,J^{-1}$ for both measurement bases, whereas at $W=8$ it remains
below approximately $0.27$. This trend is opposite to that of the local
disturbance near the measured site, which grows with disorder in
Fig.~\ref{fig:relent-grid}. Thus, a stronger local imprint does not imply a
stronger reduction of entanglement across the chain. In the localized
regime, the disturbance remains concentrated near the measured edge and
reaches the central cut only weakly and slowly. In the delocalized regime,
it spreads more efficiently and produces a much larger change in
correlations across the cut.

\textit{Dependence on the measurement interval.}
The suppression also depends non-monotonically on $\Delta t$. At $W=2$, the
shortest interval considered, $\Delta t=0.05\,J^{-1}$, gives the weakest
suppression. The magnitude increases up to
$\Delta t\approx 1.2$--$1.6\,J^{-1}$ before decreasing again at longer
intervals. At $W=8$, the dependence is more compressed: in the $Z$ basis,
the strongest suppression occurs at
$\Delta t=0.3\,J^{-1}$, with a nearly identical value at
$0.4\,J^{-1}$, while in the
$X$ basis most intervals give similar results apart from the shortest one.

\begin{figure}
  \centering  \includegraphics[width=0.95\linewidth]{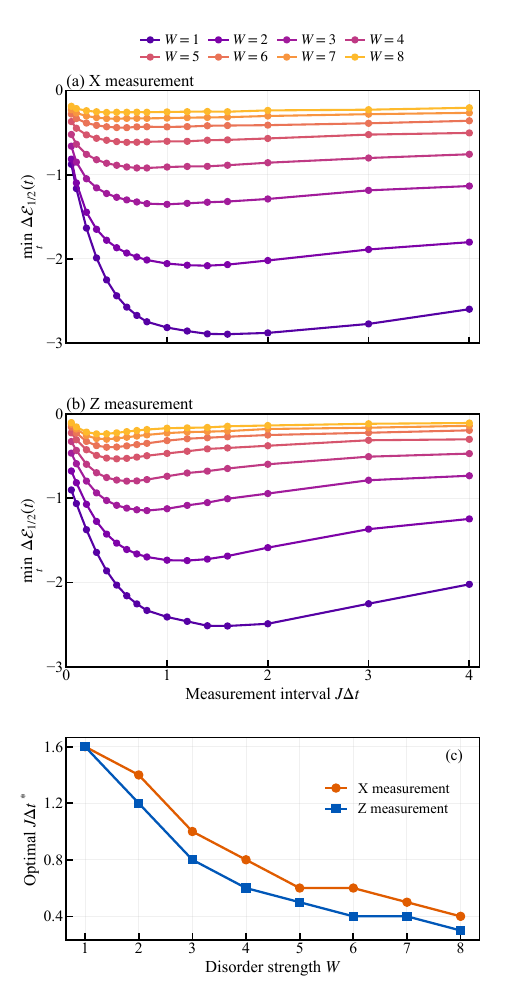}
  \caption{Largest suppression of half-chain logarithmic negativity within $t\leq30\,J^{-1}$ for an $N=8$ chain initialized in the N\'eel state, averaged over 100 disorder realizations.(a,b) $\min_t\Delta\mathcal{E}_{1/2}(t)$ versus measurement interval for $X$- and $Z$-basis measurements, respectively, at $W=1,\ldots,8$. (c) The sampled interval $\Delta t^*$ giving the largest suppression on the 16-point interval grid.}
  \label{fig:zeno-peak}
\end{figure}

Figure~\ref{fig:zeno-peak} shows the largest suppression of
half-chain logarithmic negativity within $t\leq30\,J^{-1}$ as a
function of the measurement interval $\Delta t$. For both bases,
the strongest suppression occurs at an intermediate interval
$\Delta t^*$, which generally shifts to shorter times as disorder
increases. At stronger disorder, the $X$-basis curves are shallow
near their minima, making $\Delta t^*$ less sharply defined.

\textit{Basis dependence.}
The two measurement bases give qualitatively similar responses: the same
non-monotonic dependence on $\Delta t$, comparable optimal intervals, and
a modest advantage for $X$ measurements near the optimum
(Fig.~\ref{fig:zeno-peak}). They separate at longer intervals. Beyond the
optimum, the $Z$-basis suppression weakens much faster with increasing
$\Delta t$ than the $X$-basis suppression, so that the difference between
the bases is largest for infrequent measurements. This separation has a
natural origin in the structure of the measurement channel, discussed in
Sec.~\ref{sec:spectral}.

\textit{Disentanglement speed.}
The non-monotonic dependence on $\Delta t$ reflects a competition between
the frequency of measurement and the time available for unitary dynamics
to spread correlations before the next measurement. For very short
intervals, successive measurements approach the Zeno limit of
Eq.~\eqref{eq:zenolimit}, suppressing the dynamics responsible for
redistributing entanglement. For very long intervals, measurements are too
infrequent to efficiently remove the coherences generated during the
intervening evolution. At intermediate intervals, these two effects are
balanced, resulting in the fastest suppression of half-chain entanglement.
Per measurement, longer intervals are always more effective; the optimum
arises because longer intervals also mean fewer measurements per unit
time.

The distinction is between the asymptotic amount of entanglement removed
and the rate at which it is removed. For any $\Delta t>0$, the measured
evolution approaches a featureless fixed point of $\mathcal{F}_\alpha$: the
infinite-temperature state $I/d$ for $X$ measurements, and the maximally
mixed state within the initial magnetization sector for $Z$ measurements.
Both are diagonal in the product basis and hence have zero half-chain
negativity. Thus, the long-time negativity difference approaches
\[
\Delta\mathcal{E}_{1/2}(t\to\infty)
=
-\overline{\mathcal{E}}_{1/2}^{\rm no\,meas},
\]
where the overline denotes the long-time average of the unmeasured
negativity. This limit is independent of $\Delta t$ and of the measurement
basis. The measurement interval therefore controls how rapidly the limiting
value is reached, rather than the value itself.

This distinction is evident when the evolution is continued beyond our
observation window. For $N=6$ and $W=2$ with
$X$ measurements (not shown), $\Delta\mathcal{E}_{1/2}$ at
$t=10\,J^{-1}$ depends strongly on the measurement interval, whereas by
$t=300\,J^{-1}$ the values for different intervals have largely
converged, approaching $-1.78$ for $\Delta t=1.0\,J^{-1}$ and $-1.65$ for
$\Delta t=0.05\,J^{-1}$. The residual entanglement at the shortest
interval reflects the slow relaxation of the measured channel near the
Zeno limit, where all decay rates vanish [Eq.~\eqref{eq:zeno}], so that
the relaxation time $1/\gamma_{\rm slowest}$ exceeds the simulated time.
For $Z$ measurements, whose slowest rates are orders of magnitude smaller
(Fig.~\ref{fig:rates}), the asymptotic value is not reached within the
times accessible to us. The curves in Fig.~\ref{fig:negativity-frequency}
are still decreasing at $t_{\max}=30\,J^{-1}$, so
$\min_t\Delta\mathcal{E}_{1/2}(t)$ measures the disentanglement achieved
within a fixed time window, and its maximum identifies the interval at
which entanglement is removed most rapidly. This dependence of the
disentanglement speed on the measurement interval is what we relate to
the decay rates of the Floquet channel in Sec.~\ref{sec:spectral}.

\section{Spectral structure of the measured channel}

\label{sec:spectral}

The results of Sec.~\ref{sec:negativity} identify an optimal
measurement interval $\Delta t^*$ for the fastest suppression of
cross-cut entanglement over the observation window. The corresponding
timescales are encoded in the spectrum of the one-cycle channel
$\mathcal{F}_\alpha(\Delta t)$: an eigenmode with eigenvalue
$\lambda_a$ decays as $|\lambda_a|^n$ after $n$ cycles, corresponding
to a decay rate $\gamma_a=-\ln|\lambda_a|/\Delta t$ per unit time.
In this section, we diagonalize $\mathcal{F}_\alpha$ exactly for
$N=6$, using 100 disorder realizations and 14 intervals between
$0.05$ and $2.0\,J^{-1}$. For the same disorder realizations, we
also compute the negativity trajectories and find that the optimal intervals for $N=6$ and $N=8$ are close and exhibit the same overall shift towards shorter intervals with increasing disorder. We first establish rigorous constraints on the spectrum, then examine the structure of its eigenmodes, and finally discuss how these spectral properties relate to the observed disentanglement.
\subsection{Spectrum: the Zeno bound and the basis dependence}
\label{sec:spectrum}

\begin{figure*}[t]
  \centering
  \includegraphics[width=0.85\textwidth]{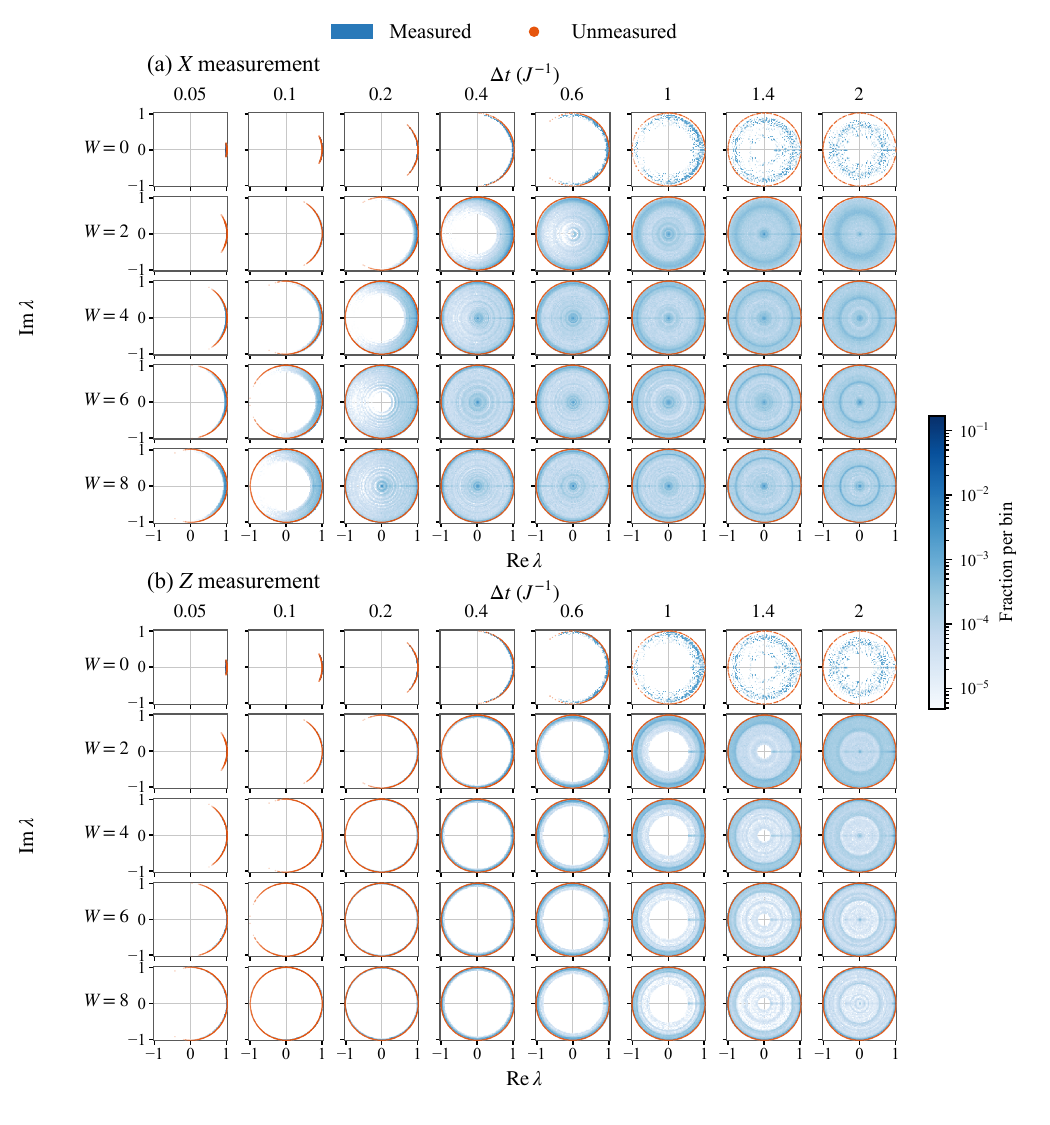}
  \caption{One-cycle channel spectra for $N=6$, with (a) $X$-basis
  and (b) $Z$-basis measurements. Rows show $W=0,2,4,6,8$;
  columns show eight selected measurement intervals from the
  14-point grid used in the spectral analysis.
  Blue shading gives the fraction of retained measured-channel
  eigenvalues in each complex-plane bin, using a shared logarithmic
  colour scale. Orange markers show occupied angular bins of the
  unmeasured unitary-channel spectrum. Disordered cases use 100
  realizations; $W=0$ is deterministic. The 2048 structural zero
  eigenvalues of the full measured channel are omitted.}
  \label{fig:spectra}
\end{figure*}

In the eigenoperator basis of the unmeasured evolution,
$|E_{ab}\rangle\!\rangle\equiv|E_a\rangle\langle E_b|$, the unitary channel
is diagonal, $\mathcal{U}_{\Delta t}=D(\Delta t)=\mathrm{diag}\,
e^{-i\omega_{ab}\Delta t}$ with $\omega_{ab}=E_a-E_b$, and its spectrum lies
on the unit circle. As shown in Sec.~\ref{sec:model}, the nonzero spectrum
of $\mathcal{F}_\alpha$ is that of the compression
\begin{equation}
  \tilde{\mathcal F}_\alpha(\Delta t)=\mathcal{M}_\alpha\,D(\Delta t)\,\mathcal{M}_\alpha
  \label{eq:compression}
\end{equation}
onto the $d^2/2$-dimensional range of the projector $\mathcal{M}_\alpha$.
Figure~\ref{fig:spectra} compares the measured and unmeasured spectra for
both bases across $W$ and $\Delta t$. Two exact statements follow from
Eq.~\eqref{eq:compression}.

\textit{(i) Crescent-shaped spectra and the Zeno bound.} Let $|v\rangle\!\rangle$
be a normalized eigenvector of $\tilde{\mathcal F}_\alpha$ with nonzero
eigenvalue $\lambda$. Since $\lambda\neq0$, $|v\rangle\!\rangle=\lambda^{-1}\mathcal{M}_\alpha
D\mathcal{M}_\alpha|v\rangle\!\rangle$ is an output of the measurement
channel, i.e.\ it lies in the subspace retained by the measurement, so
$\mathcal{M}_\alpha|v\rangle\!\rangle=|v\rangle\!\rangle$. Using
$\mathcal{M}_\alpha^\dagger=\mathcal{M}_\alpha$,
\begin{equation}
  \lambda=\langle\!\langle v|D(\Delta t)|v\rangle\!\rangle
  =\sum_{ab}|v_{ab}|^2\,e^{-i\omega_{ab}\Delta t},
  \qquad \sum_{ab}|v_{ab}|^2=1 .
  \label{eq:convex}
\end{equation}
Every eigenvalue is therefore a convex combination of points
$e^{-i\omega_{ab}\Delta t}$ of the unmeasured spectrum. Since
$\omega_{ab}=E_a-E_b$ takes both signs, these points lie on an arc
of the unit circle symmetric about the real axis, with phases in
$[-B\Delta t,B\Delta t]$, where $B=E_{\max}-E_{\min}$ is the
many-body bandwidth. The measured eigenvalues thus lie in the
convex hull of this arc. For $B\Delta t<\pi$, the arc does not
cover the full circle, and its convex hull is a circular segment,
which accounts for the crescent-shaped distribution at short
intervals in Fig.~\ref{fig:spectra}. For $B\Delta t<\pi/2$, every
point on the arc satisfies
$\mathrm{Re}\,e^{-i\omega_{ab}\Delta t}\geq\cos(B\Delta t)>0$.
Taking the real part of Eq.~\eqref{eq:convex} therefore gives
$\mathrm{Re}\,\lambda\geq\cos(B\Delta t)$, and hence
$|\lambda|\geq\cos(B\Delta t)$. This yields the bound
\begin{equation}
  \gamma=-\frac{\ln|\lambda|}{\Delta t}\;\le\;
  -\frac{\ln\cos(B\Delta t)}{\Delta t}\;\simeq\;\frac{B^2\Delta t}{2}.
  \label{eq:zeno}
\end{equation}
All decay rates therefore vanish at least linearly in the
$\Delta t\to0$ limit, which is the spectral manifestation of the
Zeno effect, Eq.~\eqref{eq:zenolimit}. This accounts for the weak
suppression at the shortest intervals: the fraction of eigenvalues
with $|\lambda|>0.99$ approaches one, while the median decay rate
increases linearly with $\Delta t$ (Fig.~\ref{fig:rates}). For $B\Delta t\geq\pi/2$ the chord passes through the origin and no lower
bound on $|\lambda|$ follows; at $B\Delta t=\pi$ the arc closes and its
convex hull becomes the full unit disk. The bound therefore applies for
$\Delta t<\pi/(2B)\simeq0.21,\,0.12,\,0.09,\,0.065\,J^{-1}$ at
$W=2,4,6,8$, which at strong disorder covers only the shortest intervals
studied. Equation~\eqref{eq:zeno} is also conservative: it involves the
full many-body bandwidth, whereas the eigenvectors generally weight a
narrower range of frequencies relevant to the measured site.

\textit{(ii) Basis dependence.}
A single measurement maps an energy coherence to
$\mathcal{M}_\alpha[|E_a\rangle\langle E_b|]
=\tfrac12\bigl(|E_a\rangle\langle E_b|
+\sigma^\alpha_1|E_a\rangle\langle E_b|\sigma^\alpha_1\bigr)$.
Its overlap with the original coherence is the corresponding
diagonal matrix element of the measurement projector in the
energy-eigenoperator basis,
\begin{equation}
  m_{ab}\equiv\langle\!\langle E_{ab}|\mathcal{M}_\alpha|E_{ab}\rangle\!\rangle
  =\tfrac12\bigl(1+s^\alpha_a s^\alpha_b\bigr),\qquad
  s^\alpha_a=\langle E_a|\sigma^\alpha_{1}|E_a\rangle .
  \label{eq:diag}
\end{equation}
Because $\mathcal{M}_\alpha$ is a Hermitian projector on operator space,
$m_{ab}$ also fixes how strongly the measurement mixes this coherence with
all others. The identity $\mathcal{M}_\alpha^2=\mathcal{M}_\alpha$, evaluated
in the orthonormal basis $\{|E_{ab}\rangle\!\rangle\}$, gives
\begin{equation}
  \sum_{cd\neq ab}\bigl|\langle\!\langle E_{cd}|\mathcal{M}_\alpha|E_{ab}\rangle\!\rangle\bigr|^2
  =m_{ab}(1-m_{ab}).
  \label{eq:mixing}
\end{equation}
Mixing therefore vanishes only when $m_{ab}\in\{0,1\}$, i.e.\ when
$s^\alpha_as^\alpha_b=\pm1$, and is maximal when $m_{ab}=1/2$. In the
former case the energy coherence is an eigenmode of the measurement
projector, the unitary evolution contributes only a phase, and $m_{ab}$
directly gives the magnitude of the corresponding channel eigenvalue.

At the level of the channel, the two measurement bases differ sharply. Since $H$
conserves $S^z_{\rm tot}$, as does any U(1)-symmetric Hamiltonian, every
eigenstate can be chosen to have definite magnetization. The operator
$\sigma^x_1$ changes $S^z_{\rm tot}$ by one, so $\sigma^x_1|E_a\rangle$ lies
in neighbouring magnetization sectors and is orthogonal to $|E_a\rangle$.
Consequently, $s^x_a=0$ identically, and $m_{ab}=1/2$ for every energy
coherence, independently of disorder. An $X$ measurement keeps half of each
coherence and transfers the other half to coherences between other
magnetization sectors: by Eq.~\eqref{eq:mixing}, every energy coherence is
maximally mixed with others, with off-diagonal weight $1/4$. For a $Z$
measurement, which conserves the magnetization, $s^z_a$ is the local
polarization of site $1$ in eigenstate $a$. As disorder grows, $\sigma^z_1$
approaches a local integral of motion, and more eigenstates become almost
fully polarized on site $1$: the fraction with $|s^z_a|>0.99$ is
$0.18,\,0.36,\,0.51,\,0.59$ for $W=2,4,6,8$. A coherence between two such
eigenstates with the same polarization has $s^z_as^z_b\approx1$; it is
approximately preserved by the measurement and, by Eq.~\eqref{eq:mixing},
hardly mixed with other coherences. Coherences between eigenstates with
opposite polarization have $s^z_as^z_b\approx-1$ and are removed; they make
up the structural zeros. The measurement basis thus controls not only how
much of each coherence survives, but whether the measurement reshapes the
eigenmodes of the dynamics at all, a distinction that reappears in the
eigenmode structure of Sec.~\ref{sec:ipr}.

\subsection{Decay rates and the optimal interval}
\label{sec:rates}

\begin{figure}[t]
  \centering
  \includegraphics[width=\linewidth]{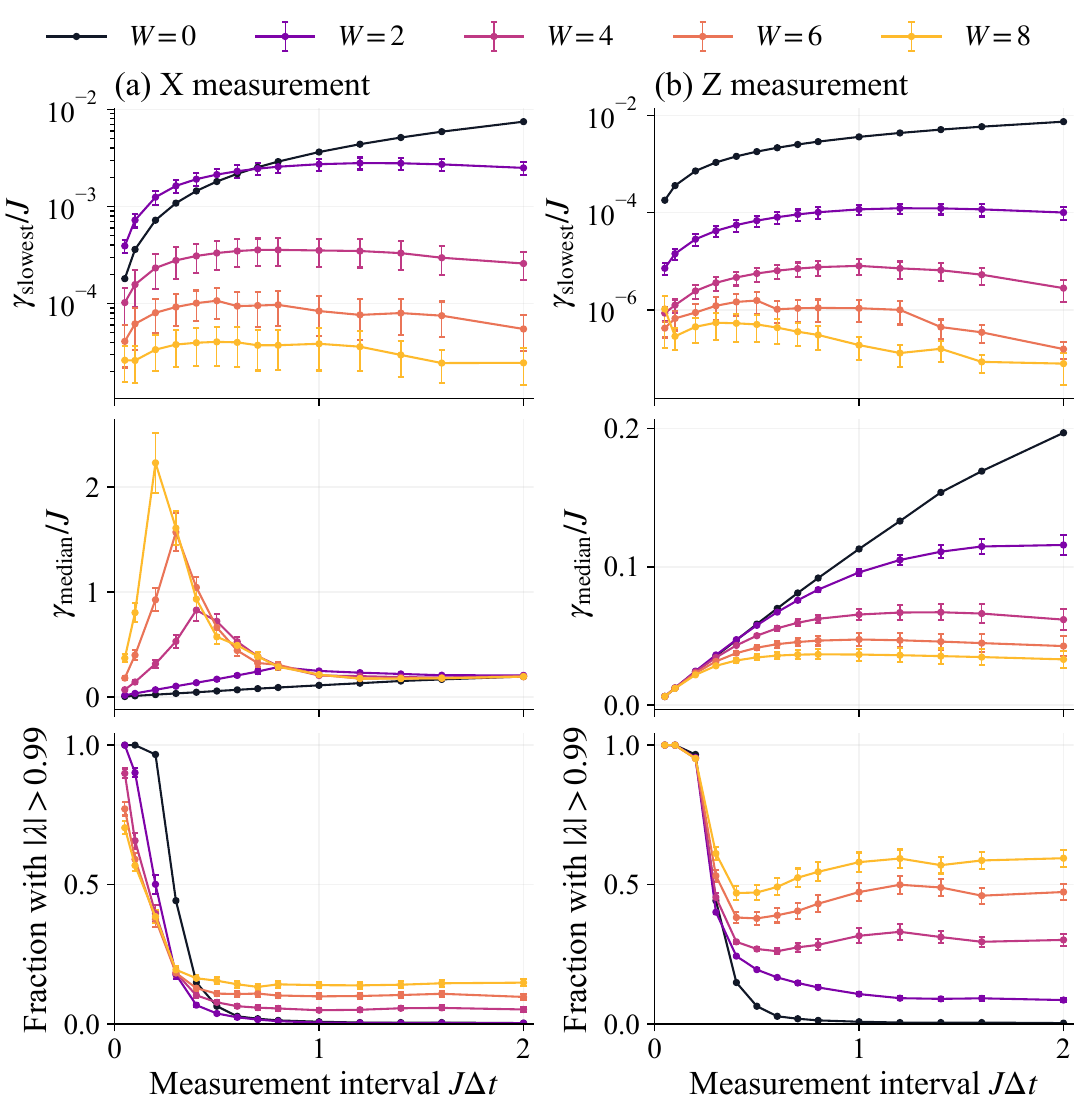}
  \caption{Decay-rate summaries of the measured channel ($N=6$, 100
  realizations, mean $\pm$ s.e.m.). (a) $X$- and (b) $Z$-basis measurement.
  Top: slowest nonzero decay rate $\gamma_{\rm slowest}$ (log scale).
  Middle: median decay rate $\gamma_{\rm median}$. Bottom: fraction of
  eigenvalues with $|\lambda|>0.99$.}
  \label{fig:rates}
\end{figure}

Figure~\ref{fig:rates} characterizes the channel spectrum through the
slowest nonzero decay rate $\gamma_{\rm slowest}$, the median decay rate
$\gamma_{\rm median}$, and the near-unit fraction, defined as the fraction
of eigenvalues with $|\lambda|>0.99$. The slowest rate sets the longest
spectral timescale, the median characterizes the bulk of the spectrum, and
the near-unit fraction measures the prevalence of weakly damped modes. In
all cases the damping per measurement, $-\ln|\lambda|=\gamma\Delta t$,
increases with $\Delta t$, whereas the rates per unit time are maximal at
intermediate intervals. This is the competition identified in
Sec.~\ref{sec:negativity}: a longer interval makes each cycle more
effective but reduces the number of cycles in a given time.

Equation~\eqref{eq:compression} organizes this competition into three
regimes, set by the product of the interval and the local frequency
$\omega_{\rm loc}$ at which the measured operator evolves. In the
\emph{Zeno regime}, $\Delta t\,\omega_{\rm loc}\ll1$, the quasiphases
$e^{-i\omega_{ab}\Delta t}$ are nearly degenerate. The measurement projector
then hybridizes the corresponding energy eigenoperators strongly, the
channel eigenmodes are set by the measurement rather than by $H$, and decay
is slow [Eq.~\eqref{eq:zeno}]. In the \emph{resolved regime},
$\Delta t\,\omega_{\rm loc}\sim1$, the quasiphases of coherences coupled by
$\mathcal M_\alpha$ are sufficiently separated to suppress their
hybridization. The channel eigenmodes then approach dressed Hamiltonian
eigenoperators, each decaying with its own diagonal factor $m_{ab}$ of
Eq.~\eqref{eq:diag}. Whether this enhances or limits the damping depends on
the basis. For $X$ measurements, $m_{ab}=1/2$ for every coherence, so every
Hamiltonian coherence is damped at each cycle. For $Z$ measurements at
strong disorder, $m_{ab}\approx1$ for coherences diagonal in the $l$-bit of
the measured site, so resolution instead protects them. In the
\emph{folded regime}, at still larger intervals, quasiphases are defined
only modulo $2\pi$. Accidental near-degeneracies between otherwise distinct
frequencies become more common and allow the projector to hybridize modes
again, while, in addition, the number of measurement cycles per unit time
decreases. The local frequency $\omega_{\rm loc}$, and hence the location
of these regimes, differs between the two bases.

\textit{The $X$-measurement channel.}
Under $H$, $\sigma^x_1$ precesses in the local field, at a frequency set by
the disorder strength. The Zeno regime is therefore restricted to
$\Delta t\ll1/W$. Accordingly, the initial rise of $\gamma_{\rm median}$
steepens rapidly with $W$, and its maximum shifts to shorter intervals in
proportion to $1/W$. Beyond the maximum, the curves for all disorder
strengths collapse onto a common decay in $1/\Delta t$. Here each cycle
damps a typical mode by a disorder-independent factor, as expected from
Eq.~\eqref{eq:diag}, where every energy coherence retains exactly half of
its weight at any $W$. The slowest rate shows the same shift of its maximum
with disorder but is suppressed by orders of magnitude as $W$ increases.
Localization thus protects the slowest modes, which is why the negativity
is still decreasing at the end of the observation window. The maximum of
$\gamma_{\rm slowest}$ closely tracks the negativity optimum $\Delta t^*_X$.
At strong disorder this maximum is broad, mirroring the weak interval
dependence of the $X$-basis suppression, and the Zeno regime lies largely
below the shortest interval considered, consistent with the reduced
near-unit fraction there. In the clean chain, $\gamma_{\rm slowest}$
increases up to the longest interval studied, consistent with a negativity
optimum that lies beyond the interval grid.

\textit{The $Z$-measurement channel.}
The operator $\sigma^z_1$ commutes with the local field and changes only
through spin exchange with its neighbour, so the $Z$ channel damps a
coherence only through this exchange, never by a fixed fraction per cycle.
Its rates are correspondingly much lower than for $X$ measurements. Their
interval dependence follows the two-site model of
Appendix~\ref{app:two_site}, in which the exchange amplitude is suppressed
as $J^2/\Omega^2$ while its frequency grows as $\Omega$. In the Zeno regime,
the decay rate then grows as $J^2\Delta t$, independently of the disorder;
it is maximal at an interval of order $1/\Omega$, and the maximum decreases
as $J^2/\Omega$. Accordingly, at short intervals the curves of
$\gamma_{\rm median}$ for all disorder strengths coincide, while at longer
intervals they develop a broad maximum that moves to shorter intervals and
decreases as $W$ grows. The slowest rate shows maxima that shift similarly
and lie close to the negativity optimum $\Delta t^*_Z$, but at values
orders of magnitude below those of the $X$ channel. The slowest $Z$ modes
are coherences diagonal in the $l$-bit of the measured site, which feel the
measurement only through the small dressing of $\sigma^z_1$.

The near-unit fraction shows the difference between the bases most
clearly. In both channels it approaches one in the Zeno limit. Beyond it,
the $X$ channel retains only a small fraction of weakly damped modes. Since
every energy coherence keeps exactly half of its weight
[Eq.~\eqref{eq:diag}], no mode involving the measured site survives, and
the remaining near-unit modes are quasi-conserved operators supported away
from it, whose number grows with localization. The $Z$ channel, in
addition, leaves intact every coherence between eigenstates of equal
site-$1$ polarization, because $\sigma^z_1$ is compatible with the
corresponding $l$-bit. Its near-unit fraction is therefore much larger and grows with disorder, as expected from Eq.~\eqref{eq:diag} at long intervals. At
strong disorder it passes through a minimum close to the negativity
optimum. This minimum marks the crossover from the Zeno to the resolved
regime. Just beyond the Zeno regime, the measurement still mixes the
coherences between eigenstates of equal site-$1$ polarization with others,
and damps them. In the resolved regime these coherences decouple and,
since $m_{ab}\approx1$ for them, survive essentially undamped. The
strongest $Z$-basis suppression thus occurs at the onset of the resolved
regime, the interval that damps the largest part of the spectrum before
the $l$-bit-diagonal coherences are protected. Beyond this onset, an
increasing part of the $Z$ spectrum is protected, whereas $X$ measurements
continue to damp every coherence. This is why the two bases give similar
suppression near the optimum but separate at longer intervals, where the
$Z$-basis suppression falls off much faster (Fig.~\ref{fig:zeno-peak}). At
weak disorder, where $\sigma^z_1$ is far from a conserved quantity, these
coherences are not protected, the crossover is absent, and the near-unit
fraction decreases monotonically.

\begin{figure*}[t]
  \centering
  \includegraphics[width=\textwidth]{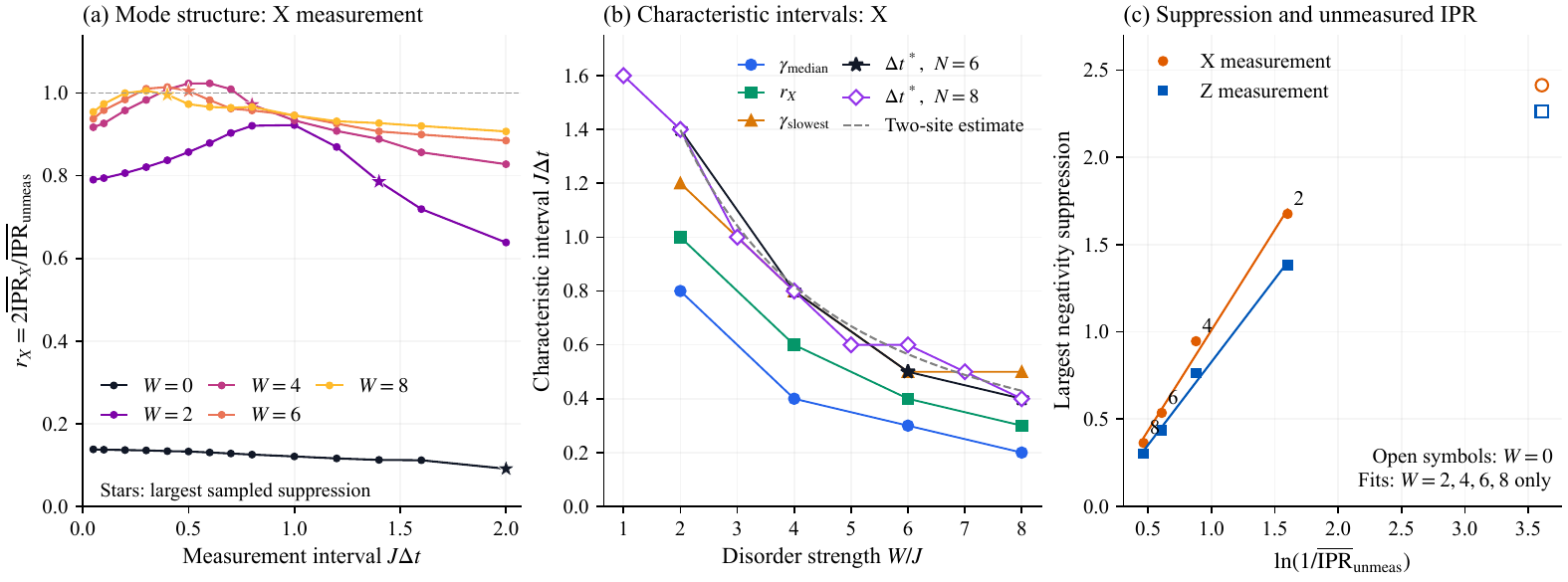}
  \caption{Eigenmode structure and characteristic intervals ($N=6$, 100
  realizations). (a) Normalized eigenmode IPR of the $X$ channel,
  $r_X=2\overline{\mathrm{IPR}}_X/\overline{\mathrm{IPR}}_{\rm unmeas}$,
  versus measurement interval. Stars mark the interval of largest
  negativity suppression $\Delta t^*$. (b) Characteristic intervals versus
  disorder: peaks of $\gamma_{\rm median}$, $r_X$ and $\gamma_{\rm slowest}$,
  and $\Delta t^*$ for $N=6$ and $N=8$. The line is the two-site estimate
  $2.33/\sqrt{J^2+\langle|\delta h|\rangle^2}$ with
  $\langle|\delta h|\rangle=2W/3$. (c) Largest negativity suppression
  versus $\ln\mathrm{PR}_{\rm unmeas}$ for $X$ and $Z$ measurements, with
  linear fits.}
  \label{fig:ipr}
\end{figure*}

For both measurement bases, the characteristic intervals are governed
by the local dynamics of the measured spin. For $X$-basis measurements,
the optimal interval $\Delta t^*$ decreases with increasing disorder
for both $N=6$ and $N=8$ [Fig.~\ref{fig:ipr}(b)]. The two-site estimate
$\Delta t^*\simeq2.33/\Omega$ from Appendix~\ref{app:two_site}, evaluated
at the typical field mismatch $\langle|\delta h|\rangle=2W/3$, captures
this overall trend. The two bases probe different local processes.
For $X$-basis measurements, the relevant timescale is set by precession
in the local field. For $Z$-basis measurements, it is set by spin
exchange with the neighbouring site. The local origin of the
timescale makes the optimal interval predictable from local quantities
alone. The response it controls, however, is a many-body one. How strongly
the entanglement across the chain is suppressed, whether the disturbance
reaches the central cut, and the fact that it acts on non-local
correlations while the local imprint can behave oppositely, are all set by
the delocalization of the eigenmodes and by propagation through the chain.
None of these is captured by the two-site model.

\subsection{Eigenmode structure}
\label{sec:ipr}

\begin{figure*}[t]
  \centering
  \includegraphics[width=0.8\textwidth]{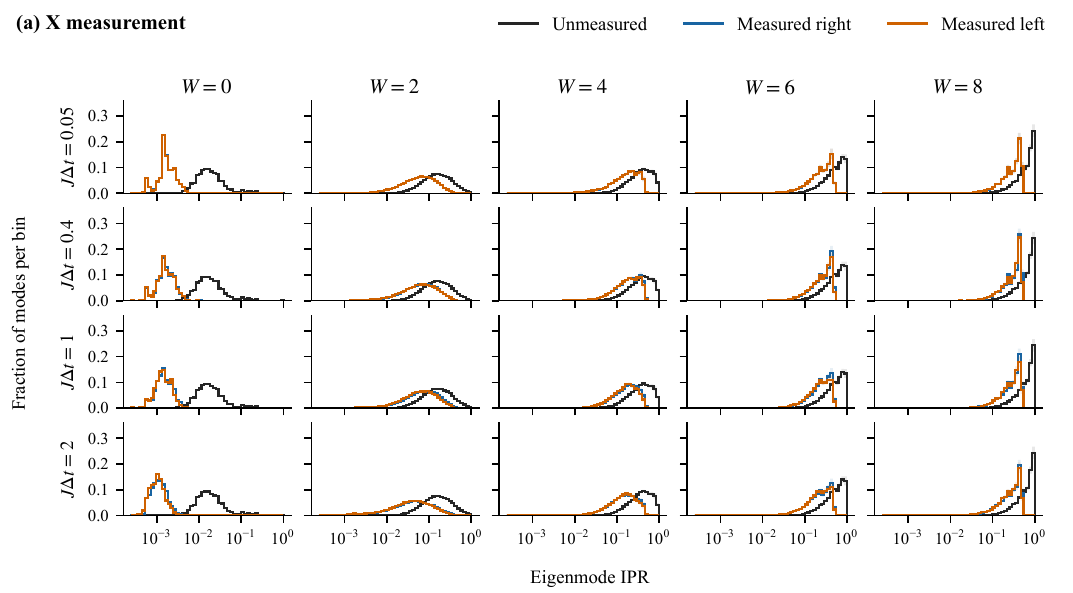}

  \vspace{0.5em}

  \includegraphics[width=0.8\textwidth]{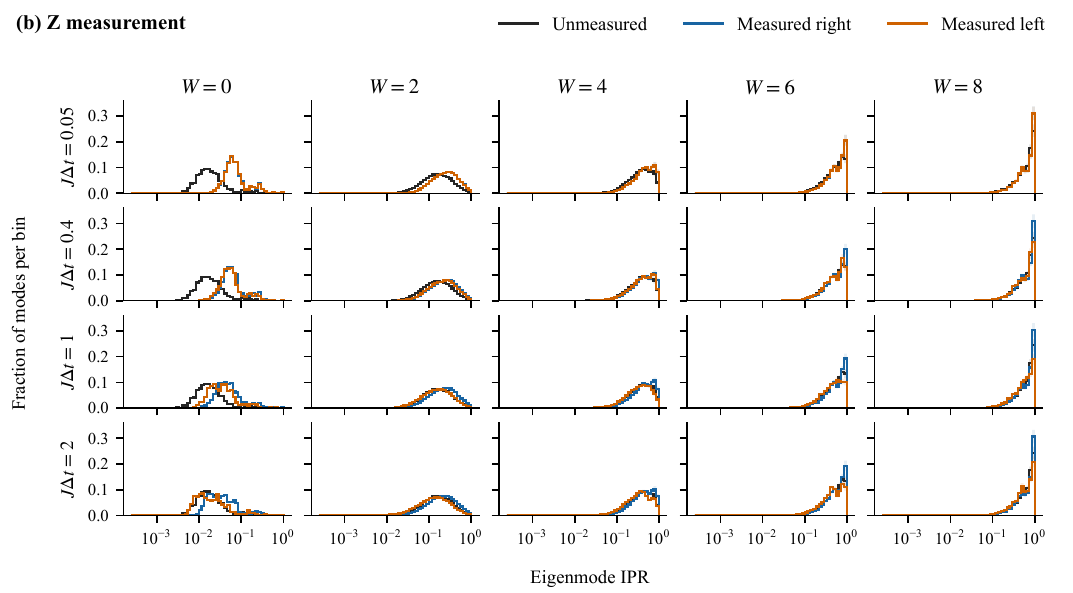}
  \caption{Eigenmode IPR distributions in the computational operator basis for $N=6$: (a) $X$- and (b) $Z$-basis measurements. Columns correspond to $W=0,2,4,6,8$, and rows to $J\Delta t=0.05,0.4,1,2$. Black curves show the unmeasured eigenoperators $|E_a\rangle\langle E_b|$; blue and orange curves show the measured right and left eigenmodes, respectively. Histograms are normalized separately over the 4096 unmeasured or 2048 retained measured modes and averaged over 100 disorder realizations for $W>0$. For $W=0$, a  single deterministic realization is used.}
  \label{fig:ipr-dist}
\end{figure*}

The spectrum determines the decay timescales of the measured dynamics,
while the structure of its eigenmodes reveals how the measurement reshapes
the underlying Hamiltonian dynamics. We characterize this structure through
the inverse participation ratio
\[
\mathrm{IPR}(R)=\sum_{s,s'}|\langle s|R|s'\rangle|^4,
\]
of the normalized right eigenmodes $R$ in the computational operator basis
$\{|s\rangle\langle s'|\}$ [Fig.~\ref{fig:ipr-dist}]. As a reference, we
compute the IPR of the unmeasured eigenoperators $|E_a\rangle\langle E_b|$,
which factorizes into the product of the state IPRs,
$\mathrm{IPR}_a\mathrm{IPR}_b$. These eigenoperators become increasingly
localized with disorder. The retained $X$-measurement subspace is
$\mathrm{span}\{\mathbb I_1,\sigma^x_1\}\otimes(\cdots)$. Since each of
$\mathbb I_1$ and $\sigma^x_1$ has two equal entries in the computational
basis, the IPR of any normalized mode in this subspace is bounded by $1/2$.
This explains the pile-up at $\mathrm{IPR}_X=0.5$ at strong disorder. We
therefore compare the measured and unmeasured modes through
\[
r_X=\frac{2\,\overline{\mathrm{IPR}}_X}{\overline{\mathrm{IPR}}_{\rm unmeas}},
\]
so that $r_X\simeq1$ indicates comparable degrees of localization. At $W=0$,
degeneracies make the unmeasured eigenbasis, and hence its IPR, basis
dependent; we therefore use the clean-chain IPR primarily to compare
overall magnitudes rather than interval dependence. The IPR characterizes
only the structure of the eigenmodes. The negativity depends in addition on
their decay rates, on the overlap of the initial state with them, and on the
non-linear dependence of the trace norm on the density matrix. The IPR
therefore identifies regimes and mechanisms, while the size of the effect
on entanglement is set by the combination of these factors.

At weak disorder the two bases shift the IPR in opposite directions
[Fig.~\ref{fig:ipr-dist}], reflecting the symmetries each measurement
preserves. Since $H$ conserves $S^z_{\rm tot}$, every eigenoperator
$|E_a\rangle\langle E_b|$ has definite magnetizations of ket and bra and
lies within a single pair of magnetization sectors. A $Z$ measurement
conserves both magnetizations, so its eigenmodes remain within a single
sector pair and are, in addition, restricted to operators diagonal on
site $1$. When the energy coherences are spread over components diagonal
and off-diagonal on site $1$, as in the delocalized regime, this
restriction confines the measured modes to fewer configurations and
increases their IPR relative to the unmeasured eigenoperators. At strong
disorder the coherences that survive the measurement are already nearly
diagonal on site $1$, and the two distributions coincide. An $X$
measurement, in contrast, changes the magnetization of ket and bra and
conserves only the parity of their sum, so it couples coherences in
different sector pairs. When such coherences are close in quasiphase, the
measured modes spread over many sector pairs, and their IPR falls below
that of the unmeasured eigenoperators even after the kinematic factor of
two is removed.

For $X$ measurements, $r_X(\Delta t)$ follows the sequence of regimes
introduced in Sec.~\ref{sec:rates} for all $W>0$ [Fig.~\ref{fig:ipr}(a)].
It lies below unity in the Zeno regime, reaches a maximum close to $r_X=1$
at an intermediate interval, and decreases again in the folded regime. The
position of the maximum shifts to shorter intervals with increasing
disorder, approximately as $1/W$. At the maximum, the measured eigenmodes
are as localized as the Hamiltonian eigenoperators, as expected in the
resolved regime, where the channel eigenmodes approach the energy
coherences $|E_a\rangle\langle E_b|$ themselves. The same behaviour is found
when the ensemble is characterized by the median rather than the mean IPR,
and for the left eigenmodes, whose maxima occur at slightly shorter
intervals; in all cases the variation with $\Delta t$ is well outside the
statistical uncertainty of the disorder average.

The maximum of $r_X$ tracks the negativity optimum $\Delta t^*_X$, lying
slightly below it, while the maxima for the left eigenmodes coincide more
closely with the peaks of $\gamma_{\rm median}$. Entanglement is therefore
removed fastest where the measurement changes the eigenmodes least. This
follows from how a coherence that carries entanglement is damped. If the
coherence $|E_a\rangle\langle E_b|$ is itself an eigenmode of the channel,
it is reduced by the same factor at every cycle. If instead it is a
superposition of several channel eigenmodes with different eigenvalues,
its components along rapidly decaying modes are removed, but its
components along slowly decaying modes survive, and the coherence is only
partially removed. In the Zeno regime, the latter case is extreme: after
the first measurement, the remaining part of every coherence lies in
modes with $|\lambda|\simeq1$ and is not damped further. The eigenmodes
differ most strongly from the energy coherences here, yet they hardly
decay. In the folded regime, the coherences again become superpositions
of several eigenmodes, now through accidental near-degeneracies of the
quasiphases. These modes are not protected, and each measurement still
removes a finite fraction of every coherence. This fraction is bounded,
however, so lengthening the interval barely increases the damping per
cycle while reducing the number of cycles per unit time. In the resolved
regime, both limitations are absent: each coherence is its own decaying
mode, and for $X$ measurements it retains only half of its weight
[Eq.~\eqref{eq:diag}] at every cycle, with cycles still frequent. In the
clean chain, the negativity suppression continues to increase up to the
largest interval studied, so its optimum lies beyond our grid; because of
the degeneracies, we do not use the clean-chain IPR to locate the regimes
there.

For $Z$ measurements at strong disorder, $\overline{\mathrm{IPR}}_Z$ is
nearly independent of $\Delta t$, and its distribution is sharply peaked
near unity [Fig.~\ref{fig:ipr-dist}]. Since $\sigma^z_1$ approaches a local
integral of motion, $\mathcal M_Z$ is nearly diagonal in the
energy-eigenoperator basis and, by Eq.~\eqref{eq:mixing}, mixes very few
coherences. The channel eigenmodes therefore remain close to the energy
coherences at all intervals, and the interval dependence of the
entanglement suppression is set by their damping, as described by the
decay rates and the near-unit fraction in Sec.~\ref{sec:rates}. At weaker
disorder, where $\sigma^z_1$ is far from a conserved quantity, the $Z$
eigenmodes become more delocalized as $\Delta t$ increases, most clearly at
$W=0$ and $2$.

The deviation of $r_X$ from unity also changes systematically with
disorder. In the clean chain, the measured modes are roughly an order of
magnitude more delocalized than the Hamiltonian eigenoperators at every
interval. At $W=2$ they remain more delocalized at every interval, whereas
for $W\geq4$ there is an interval at which the two agree closely. At weak
disorder, the measurement thus changes the eigenmodes substantially,
whereas at strong disorder they retain the structure of the Hamiltonian
eigenoperators and the measurement acts mainly through their damping.
This difference does not originate in the measurement itself: by
Eq.~\eqref{eq:mixing}, $\mathcal{M}_X$ couples every energy coherence to
others with the same weight at all disorder strengths. It originates in
the spectrum. Deep in the localized regime, flipping the $l$-bit of the
measured site costs an energy of the order of the local field, so the
coherences coupled across magnetization sectors have well-separated
quasiphases and cannot hybridize. In the delocalized regime, they are
dense in frequency, and near-degeneracies are unavoidable at every
interval. The stronger change of the eigenmodes at
weak disorder is therefore just a signature of delocalization, and does not explain the entanglement suppression found there.

The size of the suppression is instead related to how far the Hamiltonian
eigenoperators extend, since a measurement at site $1$ affects the
entanglement across the central cut only through eigenoperators that
connect the two. Defining the participation ratio
$\mathrm{PR}_{\rm unmeas}=1/\overline{\mathrm{IPR}}_{\rm unmeas}$, which
estimates the number of operator configurations occupied by an unmeasured
eigenoperator, the largest suppression over $W=2$--$8$ follows the
empirical relation
\begin{equation}
  -\min_t\Delta\mathcal{E}_{1/2}\simeq
  a_\alpha\ln \mathrm{PR}_{\rm unmeas}+b_\alpha,
  \label{eq:scaling}
\end{equation}
with comparable slopes for the two measurement bases
[Fig.~\ref{fig:ipr}(c)]. The clean chain lies below this trend because the
suppression saturates: within the simulated window, the measurement
already removes nearly all of the entanglement present in the unmeasured
evolution.

Together, the spectrum and eigenmodes account for the timescales and
trends of the measured dynamics: the Zeno suppression at short intervals,
the $1/W$ scaling of the optimal interval, the basis dependence and its
growth at long intervals, and the link between delocalization and the size
of the effect. The negativity combines these ingredients non-linearly, and
its optimum is specifically a property of entanglement. A linear measure of
the disturbance at the cut shows this most clearly. For $N=6$ and $W=2$
(not shown), the trace distance between the measured and unmeasured
two-site states across the central bond is largest for the most frequent
measurements and decreases monotonically with $\Delta t$, while the
negativity suppression is largest at $\Delta t^*$. Frequent measurements
disturb the state at the cut the most but remove the least entanglement
across it.
\section{Discussion}

\label{sec:discussion}

Repeated non-selective measurements on a single edge site eventually
disentangle the two halves of a disordered Heisenberg chain, as the
measured dynamics approaches a separable fixed point. The central
question to ask is therefore what is the speed of this disentanglement? We find that
the suppression of cross-cut entanglement is fastest at an intermediate
measurement interval $\Delta t^*$, reflecting a competition between
the damping induced by each measurement and the frequency with which
measurements are applied. The optimal interval follows an approximate
$1/W$ scaling over the disorder range studied and is set by local energy
scales at the measured site, rather than by the many-body bandwidth. The
magnitude of the entanglement suppression, however, is determined by the
many-body dynamics. Disorder enhances the local imprint of the measurement
while suppressing its effect on entanglement across the chain. The
eigenmode structure helps explain this contrast: at weak disorder the
measurement reshapes the eigenmodes of the dynamics, whereas at strong
disorder it primarily damps the localized eigenoperators of $H$. The
measurement-basis dependence follows from symmetry. Because $H$
conserves $S^z_{\rm tot}$, the measurement projector in the $X$ basis
has a diagonal matrix element of exactly $1/2$ for every energy
coherence, with the maximum possible total off-diagonal mixing weight,
independently of disorder. In contrast, a $Z$ measurement becomes
increasingly compatible with a local integral of motion as disorder
grows~\cite{Lunt_2020}. Near the optimal interval, both measurements
act mainly by interrupting the exchange dynamics of the measured spin,
and give similar suppression. At longer intervals they separate: once
the measurement resolves the energy coherences, a $Z$ measurement
leaves those diagonal in the measured $l$-bit approximately undamped,
whereas an $X$ measurement continues to act on all energy coherences.
By the same U(1) symmetry, $Y$-basis measurements are equivalent to
$X$-basis ones.

The protocol can also be viewed as an intervention-based probe in the
spirit of quantum Liang information flow~\cite{Ghosh_2025}, where
the influence of a subsystem is assessed by removing it or decoupling
its bonds. Here, the intervention is a physical measurement that leaves
the Hamiltonian and the connectivity of the chain unchanged, dephasing
the global state with respect to a chosen basis of the measured site.
The response therefore probes how local quantum coherence influences
the subsequent many-body dynamics, while its basis dependence
distinguishes it from removal-based interventions. Establishing a
quantitative relation between these two approaches remains an
interesting open question.

The protocol requires only repeated mid-circuit measurements of a single
qubit, without feedback or post-selection, as available on trapped-ion,
superconducting, and neutral-atom
platforms~\cite{Noel_2022,Koh_2023,Hoke_2023,Bluvstein_2024}. Since the
measurement outcomes are discarded, the same non-selective channel can
be implemented through local dephasing using an ancilla. Our results
also provide a practical criterion for choosing the measurement interval.
When the total evolution time is the limiting resource, $\Delta t^*$
maximizes the suppression achieved within that time. When measurements
themselves are costly, longer intervals can provide greater suppression
per measurement, at the expense of a slower overall disentanglement
process.

Our results are based on exact simulations for $N=8$, with the spectral
analysis performed at $N=6$. These system sizes establish the observed
trends but are insufficient to determine the functional form of the
disturbance front in the localized regime. Natural extensions include
larger systems using trajectory or tensor-network methods, measurements
at bulk or multiple sites, weak measurements, and selective dynamics in
which measurement outcomes are retained. The latter would connect our
setting to measurement-induced entanglement
transitions~\cite{Li_2018,Skinner_2019}, while retaining a spatially
localized monitoring protocol.

Our results establish repeated local measurement as a controllable
intervention for probing the relation between local quantum coherence
and many-body entanglement. The timescale of the intervention can be
chosen through local dynamical properties, while the speed with which
it disentangles distant parts of the system reveals the underlying
many-body propagation and eigenmode structure.
\section*{Acknowledgements}
RG, MS and SB acknowledge EPSRC-SFI funded project EP/X039889/1
(GeQuantumBus).

\bibliography{references}

\appendix

\section{Two-site dynamics under periodic local measurements}
\label{app:two_site}

To isolate the local mechanism underlying the measurement-induced
entanglement dynamics, we consider the two-site version of the
Hamiltonian introduced in the main text,
\begin{equation}
H_{12}
=
J\,\mathbf{S}_1\cdot\mathbf{S}_2
+
\frac{h_1}{2}Z_1
+
\frac{h_2}{2}Z_2.
\label{eq:two_site_H}
\end{equation}

We consider the repeated unitary--measurement cycles introduced
in the main text. After the initial preparation and first
measurement, each cycle consists of unitary evolution for
$\Delta t$ followed by a nonselective measurement on spin $1$.  Here we use the
two-site model to obtain an explicit analytic description of the
competition between unitary entanglement generation and local
measurement.

\subsection{Unitary dynamics}

Introducing
\begin{equation}
\delta h=h_1-h_2,
\qquad
\bar h=\frac{h_1+h_2}{2},
\qquad
\Omega=\sqrt{J^2+\delta h^2},
\end{equation}
the Hamiltonian in the basis
$\{
|\uparrow\uparrow\rangle,
|\uparrow\downarrow\rangle,
|\downarrow\uparrow\rangle,
|\downarrow\downarrow\rangle
\}$
takes the form
\begin{equation}
H_{12}
=
\begin{pmatrix}
\frac{J}{4}+\bar h & 0 & 0 & 0\\
0 & -\frac{J}{4}+\frac{\delta h}{2} & \frac{J}{2} & 0\\
0 & \frac{J}{2} & -\frac{J}{4}-\frac{\delta h}{2} & 0\\
0 & 0 & 0 & \frac{J}{4}-\bar h
\end{pmatrix}.
\label{eq:two_site_matrix}
\end{equation}

Starting from the Néel state
\begin{equation}
|\psi_0\rangle=|\uparrow\downarrow\rangle,
\end{equation}
the dynamics remains in the one-excitation sector.  After a unitary
evolution time $\tau$, the state can be written as
\begin{equation}
|\psi(\tau)\rangle
=
A(\tau)|\uparrow\downarrow\rangle
+
B(\tau)|\downarrow\uparrow\rangle,
\label{eq:two_site_state}
\end{equation}
up to an overall phase, with
\begin{align}
A(\tau)
&=
\cos\left(\frac{\Omega\tau}{2}\right)
-i\frac{\delta h}{\Omega}
\sin\left(\frac{\Omega\tau}{2}\right),
\\
B(\tau)
&=
-i\frac{J}{\Omega}
\sin\left(\frac{\Omega\tau}{2}\right).
\end{align}
Consequently, the probability of exchanging the two spins is
\begin{equation}
p_{\mathrm{ex}}(\tau)
=
|B(\tau)|^2
=
\frac{J^2}{J^2+\delta h^2}
\sin^2\left(\frac{\Omega\tau}{2}\right).
\label{eq:pex}
\end{equation}

\subsection{Entropy and negativity under a local measurement}

The two-site model makes explicit an important distinction between
subsystem entropy and entanglement in the presence of a nonselective
measurement.  Before the measurement, the state in
Eq.~\eqref{eq:two_site_state} is pure, and the reduced density matrix
of either spin has eigenvalues
$p_{\mathrm{ex}}$ and $1-p_{\mathrm{ex}}$.  The corresponding
von Neumann entropy is therefore
\begin{equation}
S_1(\tau)
=
H_2\left(p_{\mathrm{ex}}(\tau)\right),
\label{eq:two_site_entropy}
\end{equation}
where
\begin{equation}
H_2(p)
=
-p\log_2p-(1-p)\log_2(1-p).
\end{equation}

For the same pure two-qubit state, the negativity is
\begin{equation}
\mathcal{N}(\tau)
=
|A(\tau)B(\tau)|
=
\sqrt{
p_{\mathrm{ex}}(\tau)
\left[1-p_{\mathrm{ex}}(\tau)\right]
},
\label{eq:two_site_negativity}
\end{equation}
and the logarithmic negativity is
\begin{equation}
E_N(\tau)
=
\log_2
\left[
1+
2\sqrt{
p_{\mathrm{ex}}(\tau)
\left[1-p_{\mathrm{ex}}(\tau)\right]
}
\right].
\label{eq:two_site_logneg}
\end{equation}

Consider now a nonselective measurement of spin $1$ in the $Z$ basis.
Applying the measurement channel gives
\begin{equation}
\rho_{\mathrm{post}}^Z
=
|A(\tau)|^2
|\uparrow\downarrow\rangle
\langle\uparrow\downarrow|
+
|B(\tau)|^2
|\downarrow\uparrow\rangle
\langle\downarrow\uparrow|.
\label{eq:post_measurement_state}
\end{equation}
The measurement removes the coherence between the two states while
leaving their populations unchanged.  The resulting state is a
classical mixture of product states and is therefore separable across
the $1|2$ bipartition.  Hence,
\begin{equation}
E_N^{\mathrm{post}}=0.
\label{eq:post_negativity_zero}
\end{equation}

In contrast, tracing out spin $2$ gives
\begin{equation}
\rho_{1,\mathrm{post}}^Z
=
\begin{pmatrix}
|A(\tau)|^2&0\\
0&|B(\tau)|^2
\end{pmatrix},
\end{equation}
which has exactly the same eigenvalues as the reduced state before the
measurement.  Thus,
\begin{equation}
S_{1,\mathrm{post}}^Z
=
S_{1,\mathrm{pre}}^Z
=
H_2\left(p_{\mathrm{ex}}(\tau)\right).
\label{eq:entropy_unchanged}
\end{equation}

Therefore, immediately at the measurement instant, the local
von Neumann entropy is unchanged even though the bipartite negativity
is completely removed.  The entropy in the post-measurement state is
associated with the mixedness of the reduced state and classical
correlations, rather than with quantum entanglement.  This simple
example illustrates why subsystem entropy alone
cannot quantify entanglement once the
global state has become mixed, motivating the use of logarithmic
negativity.
\subsection{Repeated measurements and the characteristic timescale}

The vanishing of the negativity in Eq.~\eqref{eq:post_negativity_zero}
occurs immediately after each measurement.  During the subsequent
unitary interval, coherence and entanglement are regenerated by the
exchange interaction.  The monitored dynamics therefore consists of
repeated cycles of entanglement generation followed by measurement-
induced dephasing.

For $\Delta t\ll\Omega^{-1}$,
\begin{equation}
p_{\mathrm{ex}}(\Delta t)
\simeq
\frac{J^2\Delta t^2}{4}.
\end{equation}
At fixed elapsed time $s=n\Delta t$ during the periodic stage,
the cumulative short-time exchange scales as
\[
n p_{\rm ex}\sim\frac{sJ^2\Delta t}{4}.
\]
and therefore vanishes as $\Delta t\rightarrow0$.  Thus, sufficiently
frequent local measurements suppress the buildup of correlations
involving the measured spin, corresponding to a local quantum-Zeno
limit.

For larger intervals, the system has more time to generate
entanglement before each measurement.  A characteristic local
dynamical timescale is set by
\begin{equation}
\Delta t_{\mathrm{ex}}
=
\frac{\pi}{\Omega},
\end{equation}
corresponding to the first maximum of the exchange probability.
Because
\begin{equation}
\Omega=\sqrt{J^2+\delta h^2},
\end{equation}
strong disorder gives
\begin{equation}
\Delta t_{\mathrm{ex}}
\simeq
\frac{\pi}{|\delta h|}
\qquad
(|\delta h|\gg J).
\end{equation}
At the same time, the maximum exchange probability is suppressed as
\begin{equation}
p_{\mathrm{ex}}^{\mathrm{max}}
=
\frac{J^2}{J^2+\delta h^2}
\simeq
\frac{J^2}{\delta h^2}.
\end{equation}

Hence disorder simultaneously suppresses the amplitude of local
entanglement generation and introduces a shorter local dynamical
timescale.  The latter provides a natural mechanism for the shift of
the characteristic measurement interval toward smaller values as the
disorder strength is increased.  The precise optimum of the
many-body logarithmic negativity, however, also depends on propagation
through the chain and therefore cannot be identified with the
two-site exchange time alone.

For completeness, the population mode of the two-site Floquet channel
has the eigenvalue
\begin{equation}
\lambda_{\mathrm{corr}}
=
1-2p_{\mathrm{ex}}(\Delta t)
=
1-
\frac{2J^2}{J^2+\delta h^2}
\sin^2\left(
\frac{\Omega\Delta t}{2}
\right).
\label{eq:correlation_eigenvalue}
\end{equation}
After $n$ cycles following the first measurement, this mode evolves as
\begin{equation}
  C_n=C_{\rm start}\lambda_{\rm corr}^n,
\end{equation}
where $C_{\rm start}$ is its amplitude immediately after the
first measurement. Its decay rate per unit elapsed time
$s=n\Delta t$ is
\begin{equation}
\Gamma_{\mathrm{corr}}
=
-\frac{1}{\Delta t}
\ln|\lambda_{\mathrm{corr}}|.
\label{eq:correlation_decay_rate}
\end{equation}
In the strong-disorder limit, maximizing this rate gives
approximately
\begin{equation}
\Delta t_*
\simeq
\frac{2.33}{\Omega}
\simeq
\frac{2.33}{|\delta h|}.
\label{eq:optimal_interval_two_site}
\end{equation}
This scaling is not intended as a quantitative prediction for the
many-body optimum, but demonstrates explicitly how a
disorder-dependent local frequency can shift the most effective
measurement interval to shorter times.

The two-site problem thus isolates the local physics underlying the
many-body observations: measurements remove the coherence responsible
for entanglement, unitary evolution regenerates it between
measurements, and disorder suppresses the magnitude of this process
while modifying its characteristic timescale.  The full chain adds
the essential spatial ingredient, namely the propagation of the local
measurement-induced disturbance toward the central bipartition.

\end{document}